\documentclass[letterpaper]{article}
\usepackage[preprint]{radarpreprint}
\usepackage[hyphens]{url}
\usepackage{graphicx}
\usepackage{natbib}
\usepackage{caption}
\usepackage{booktabs}
\usepackage{amsmath,amsfonts,amssymb}
\usepackage{multirow}
\usepackage{pifont}

\title{K-Radar+: 4D Radar Raw ADC Dataset and \\ Array-Informed Network for Autonomous Driving}

\author {
    Dong-Hee Paek\textsuperscript{\rm 1},
    Seung-Hyun Song\textsuperscript{\rm 2},
    Woong-Chan Byun\textsuperscript{\rm 2},
    Seung-Hyun Kong\textsuperscript{\rm 2}\corresponding
}
\affiliations {
    \textsuperscript{\rm 1}Department of Future Mobility, Korea University\\
    \textsuperscript{\rm 2}CCS Graduate School of Mobility, KAIST\\
    dhpaek@korea.ac.kr, shyun@kaist.ac.kr, woonchan.byun@kaist.ac.kr, skong@kaist.ac.kr
}

\newcommand{\FDRAIN}{4DRAIN}
\newcommand{\AINB}{AINB}
\newcommand{\RS}{RS}
\newcommand{\PTC}{P2C}

\begin{document}

\maketitle

\begin{abstract}
Four-dimensional (4D) radar remains robust under adverse weather that degrades cameras and LiDAR, yet most public datasets are tapped far downstream of the signal-processing chain---point clouds or power-only tensors---irreversibly discarding phase and any use of the antenna array.
This paper presents two contributions built on one principle: expose the array physics to learning.
(1) We release K-Radar+, a multimodal 4D radar dataset spanning four weather conditions and, to our knowledge, the first to provide raw analog-to-digital-converter (ADC) samples with explicit array information (antenna-array coordinates and phase calibration)---a $39.5 \times 43.5\,\lambda$ aperture delivering truly 4D imaging.
(2) We propose the 4D Radar Array-Informed Network (4DRAIN), to our knowledge the first fully end-to-end 4D radar detector whose beamforming is driven by explicit antenna-array coordinates: Array-Informed Neural Beamforming (AINB) injects the released array information through parameter-free operations, and learns only a zero-initialized Residual Steering (RS) on the physical steering basis.
4DRAIN improves ${\rm mAP}_{3D}$ by $7.0\%$ over prior radar networks and performs comparably to LiDAR- and camera-based detectors.
Because the array is an explicit input, a single trained 4DRAIN serves both the standard and a $180^\circ$-rolled mounting by switching only the antenna-array coordinates.
K-Radar+ and all code will be publicly available.

\end{abstract}

\section{Introduction}
\label{sec:introduction}

Perception for autonomous driving has relied primarily on cameras and LiDARs, both of which operate on light and therefore degrade under adverse weather such as rain, snow, and fog~\cite{kradar,radar_survey}. Radar, operating in the microwave band, remains robust under exactly these conditions~\cite{radarmp,radar_weather,l4dr}, and recently commercialized 4D imaging radar additionally measures elevation on top of range, azimuth, and Doppler~\cite{radar_survey,survey_4d_radar}---the vertical dimension that lifts radar perception off the bird's-eye-view plane into full 3D and unlocks 3D object detection for autonomous driving.

\begin{figure*}[t]
\centering
\includegraphics[width=0.95\textwidth]{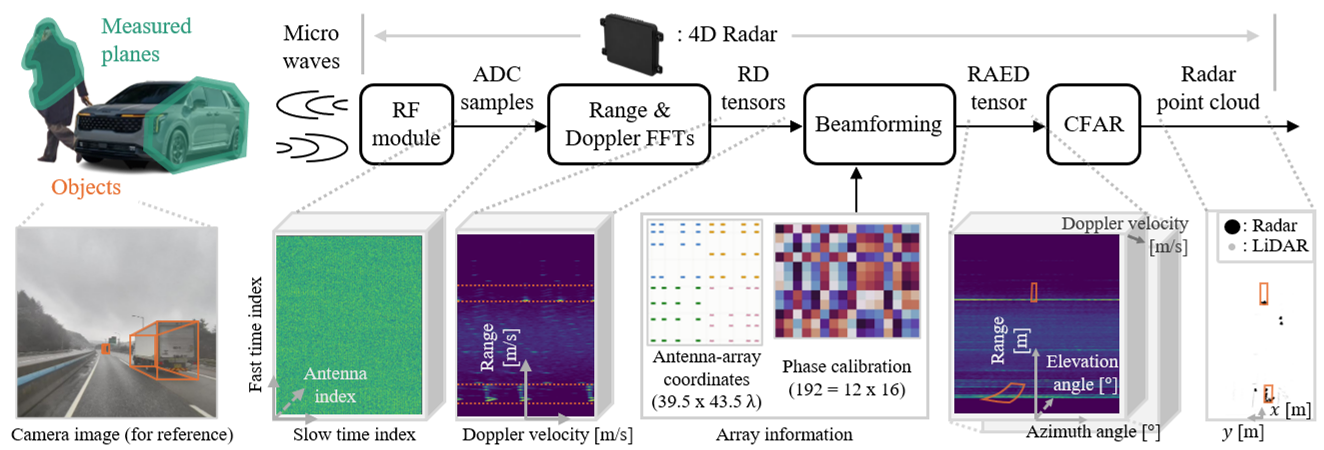}
\caption{4D radar signal-processing (SP) chain, illustrated with an actual K-Radar+ frame (left: reference scene and camera image; the radar point cloud is shown with the LiDAR point cloud in gray for reference). K-Radar+ releases the chain's origin (raw ADC) together with the array information that the beamforming stage consumes.}
\label{fig:pipeline}
\end{figure*}

A 4D radar measurement is produced by the signal-processing (SP) chain~\cite{radar_fundamentals} illustrated in Fig.~\ref{fig:pipeline}: raw analog-to-digital-converter (ADC) samples are transformed by range and Doppler fast Fourier transforms (FFTs) into a range-Doppler (RD) tensor; beamforming over the antenna-array phases---the angle-formation stage---then produces the range-azimuth-elevation-Doppler (RAED) tensor, i.e., the 4D radar tensor; finally, constant false-alarm-rate (CFAR) thresholding~\cite{cfar} yields the radar point cloud (RPC). The FFTs are linear and invertible, but the remaining transitions are not: phase is lost once the complex signal is reduced to power, and weak reflections are lost at CFAR thresholding.

A clear trend in recent research is to move the network input \emph{upstream} along this chain: from RPC-input detectors~\cite{vod,tj4dradset}, to the RAED-input RTNH~\cite{kradar}, and further to RD- and ADC-input networks such as FFTRadNet and ADCNet~\cite{fftradnet,adcnet}. Two reasons drive this migration. First, the weak returns that CFAR discards carry information precisely where it matters---adverse weather, long range, and extended targets---so upstream representations consistently improve detection~\cite{kradar,survey_4d_radar}. Second, only phase-preserving upstream representations allow learning to address angle formation and calibration~\cite{fftradnet,adcnet}.

Research in this direction, however, has been frozen by data availability rather than by algorithmic choice. Most public datasets release only post-CFAR point clouds~\cite{astyx,vod,tj4dradset} or power-only tensors~\cite{kradar}; the few that release ADC either do not disclose the antenna array (RADIal~\cite{fftradnet}) or are effectively 3D in elevation (RaDelft~\cite{radelft}; Section~\ref{sec:related_datasets}). To our knowledge, no dataset provides raw ADC together with explicit \emph{array information}---the antenna-array coordinates and phase calibration required to reproduce physical beamforming inside a network, or to learn residuals on top of it.

K-Radar~\cite{kradar} opened tensor-level 4D radar research with a large-scale dataset collected under diverse weather conditions, but its public representation is the power-only RAED tensor, on which array-level learning is impossible in principle. We release \textbf{K-Radar+}, a successor to K-Radar: a multimodal dataset providing the raw ADC of a 4D imaging radar with a $39.5\times43.5\,\lambda$ aperture and $1.5^\circ$ azimuth / $1.5^\circ$ elevation resolution~\cite{afi921}, together with the explicit array information. K-Radar+ further includes LiDARs, surround and event cameras, RTK-GPS, and IMU (Section~\ref{sec:dataset}), and is annotated with 3D objects under four weather conditions. The complete SP chain from ADC to RAED is fully implemented and released with tutorial notebooks (technical appendix).

To demonstrate the research this dataset enables, we propose the \textbf{4D Radar Array-Informed Network (\FDRAIN{})}, an ADC-input 3D detector that explicitly exploits the released array information. The proposed \emph{Array-Informed Neural Beamforming (\AINB{})} builds the physical steering basis---the steering vectors constructed from the released antenna-array coordinates---and performs phase-calibrated beamforming on it, through differentiable operations whose physical path has \emph{zero} learnable parameters, injecting verified physics into the network; its \emph{Residual Steering (\RS{})} submodule learns a zero-initialized residual weight on top of this basis, to learn only the departure that the physics does not explain. Because the array information is explicit, a change of antenna configuration requires only updating the coordinates inside \AINB{}---the trained network is \emph{re-targeted} to the modified array without further training.

Our contributions are threefold:
\begin{itemize}
    \item \textbf{K-Radar+ dataset.} The first multimodal 4D radar ADC dataset with explicit array information (antenna-array coordinates and phase calibration), released with the complete executable SP chain.
    \item \textbf{\FDRAIN{}.} The first fully end-to-end 4D radar detector whose beamforming is driven by explicit antenna-array coordinates (\AINB{} with its \RS{} submodule), improving ${\rm mAP}_{3D}$ by $7.0\%$ over prior radar networks and performing comparably to LiDAR- and camera-based detectors.
    \item \textbf{Array-aware operation.} A single trained \FDRAIN{} is aware of the antenna configuration it operates with: a physical transformation of the sensor---mounting it rolled by $180^\circ$---is absorbed exactly by the corresponding transformation of the antenna-array coordinates, so one network serves both mountings with every learned weight untouched.
\end{itemize}

\section{Related Work}
\label{sec:related}

\subsection{4D Radar Datasets}
\label{sec:related_datasets}

\begin{table*}[t]
\centering
\small
\setlength{\tabcolsep}{2.1pt}
\begin{tabular}{lcccccc}
\toprule
Dataset & \begin{tabular}[c]{@{}c@{}}Radar\\ data\end{tabular} & \begin{tabular}[c]{@{}c@{}}Array\\ information\end{tabular} & \begin{tabular}[c]{@{}c@{}}Aperture in $\lambda$\\ (in $\lambda/2$)\end{tabular} & \begin{tabular}[c]{@{}c@{}}Az./El.\\ resolution\end{tabular} & Modalities & \begin{tabular}[c]{@{}c@{}}Adverse\\ weathers\end{tabular} \\
\midrule
Astyx~\cite{astyx} & RPC & \ding{55} & Not disclosed & $1.5^\circ$\,/\,$1.5^\circ$ & 4DR, C, L & \ding{55} \\
View-of-Delft~\cite{vod} & RPC & \ding{55} & Not disclosed & $1.5^\circ$\,/\,$1.5^\circ$ & 4DR, C, L & \ding{55} \\
TJ4DRadSet~\cite{tj4dradset} & RPC & \ding{55} & Not disclosed & $0.5^\circ$\,/\,$1.0^\circ$ & 4DR, C, L & \checkmark \\
K-Radar~\cite{kradar} & RAED & \ding{55} & Not disclosed & $1^\circ$\,/\,$1^\circ$ & 4DR, C, L, G, I & \checkmark \\
RADIal~\cite{fftradnet} & ADC, RPC & \ding{55} & Not disclosed & $0.1^\circ$\,/\,$1^\circ$ & 4DR, C, L, G & \ding{55} \\
RaDelft~\cite{radelft} & ADC, RPC & partial & $43\times3.5$ ($86\times7$) & $1.4^\circ$\,/\,$18^\circ$ & 4DR, C, L & \ding{55} \\
\midrule
\textbf{K-Radar+ (ours)} & \textbf{ADC, RPC} & \textbf{\checkmark (coords\,+\,cal)} & $\mathbf{39.5\times43.5}$ ($\mathbf{79\times87}$) & $\mathbf{1.5^\circ}$\,/\,$\mathbf{1.5^\circ}$ & 4DR, C, E, L, G, I & \checkmark \\
\bottomrule
\end{tabular}
\caption{Comparison of 4D radar datasets. ``Array information'' denotes whether the explicit antenna-array coordinates and phase calibration are released; it is partial for RaDelft (Section~\ref{sec:related_datasets}). Azimuth\,/\,elevation resolutions are as reported by each dataset paper or the sensor's public documentation~\cite{tidep01012,afi921}. Both RaDelft and K-Radar+ carry $12\times16=192$ virtual channels; their elevation difference comes from how the channels are distributed over the aperture. 4DR: 4D radar, C: camera, E: event camera, L: LiDAR, G: (RTK-)GPS, I: IMU.}
\label{tab:datasets}
\end{table*}

Public 4D radar datasets are released at different tap points of the SP chain, and the tap point determines what research is possible on them (Table~\ref{tab:datasets}). Astyx~\cite{astyx}, View-of-Delft~\cite{vod}, and TJ4DRadSet~\cite{tj4dradset} provide only the post-CFAR RPC, generated by each sensor manufacturer's proprietary SP chain with no access to any upstream tap. K-Radar~\cite{kradar} provides a large-scale RAED tensor, but the tensor records power only: phase is already discarded, so array-level learning is impossible in principle. Only RADIal~\cite{fftradnet} and RaDelft~\cite{radelft} release raw ADC.

Releasing ADC alone, however, is not sufficient. Addressing the angle-formation stage requires the array information---the antenna-array coordinates and phase calibration---that beamforming consumes; RADIal discloses neither. RaDelft's sensor, per its official reference design~\cite{tidep01012}, offers $1.4^\circ$ azimuth but only $18^\circ$ elevation angular resolution: its $86\times7$ virtual elements on a $\lambda/2$ grid are packed almost entirely along azimuth, leaving a vertical aperture of only ${\sim}3.5\,\lambda$---effectively 3D in elevation. The reference-design hardware further constrains what can be collected: its antenna-array coordinates are documented, but the phase calibration is not shipped and must be measured by each user on their own unit. Moreover, the 4D radar of RaDelft~\cite{tidep01012} exposes its antennas and RF electronics---weather-protected operation would require enclosing the sensor and re-measuring the calibration behind the enclosure---and no adverse-weather acquisition is reported~\cite{radelft}. K-Radar+, by contrast, releases the ADC together with \emph{explicit array information}, and its calibration is measured on a production, radome-protected automotive sensor as deployed (Section~\ref{sec:dataset})---which is also what enables its four-condition weather coverage. Azimuth resolution is comparable between RaDelft and K-Radar+ ($1.4^\circ$ vs.\ $1.5^\circ$); the decisive difference is elevation ($18^\circ$ vs.\ $1.5^\circ$), where only K-Radar+ provides truly 4D imaging.

\subsection{4D Radar Networks}
\label{sec:related_networks}

Point-cloud-input networks apply LiDAR-born detectors such as PointPillars~\cite{pointpillars} to the radar point cloud~\cite{vod,tj4dradset}, or tailor the pillar paradigm to radar: RadarPillars~\cite{radarpillars} redesigns pillar features around the Doppler-velocity channel for efficiency. Because the post-CFAR point cloud is sparse and noisy, however, performance remains limited.

Tensor-input networks consume representations upstream of CFAR. RTNH~\cite{kradar} applies a 3D sparse CNN to the RAED tensor, demonstrating the value of the elevation dimension for 3D detection. Its power-only input, however, still forecloses phase and array information. FFTRadNet~\cite{fftradnet} recovers azimuth from the complex RD tensor by learning it on the channel axis, using no array information; TransRadar~\cite{transradar} attends over multi-view projections of the radar tensor with adaptive-directional attention; AdaRadar~\cite{adaradar} adaptively compresses the radar tensor---trading rate for detection confidence---to fit perception under bandwidth constraints; and ADCNet~\cite{adcnet} detects from raw ADC through a learnable SP module. These methods share one structural limitation: they \emph{replace} the physical angle-formation stage with learned modules. Consequently (i) the exact prior that the array geometry provides is discarded and must be rediscovered from data; and (ii) the learned angle formation implicitly overfits the specific array of the training hardware, so it cannot transfer to a different antenna configuration without training on the new configuration.

Our work chooses injection over replacement: beamforming is kept as a parameter-free differentiable operation that consumes the antenna-array coordinates and phase calibration as explicit inputs (the physical path of \AINB{}), and, within angle formation, learning is confined to a residual on top of it (\RS{}). This instantiates the model-based deep-learning principle---embed verified physics in the network instead of relearning it~\cite{mbdl}---for automotive multiple-input multiple-output (MIMO) radar arrays---possible precisely because K-Radar+ releases the array information explicitly.

\section{K-Radar+ Dataset and \FDRAIN{}}
\label{sec:dataset_method}

\subsection{K-Radar+ Dataset Overview}
\label{sec:dataset}

\begin{figure*}[t]
\centering
\includegraphics[width=0.98\textwidth]{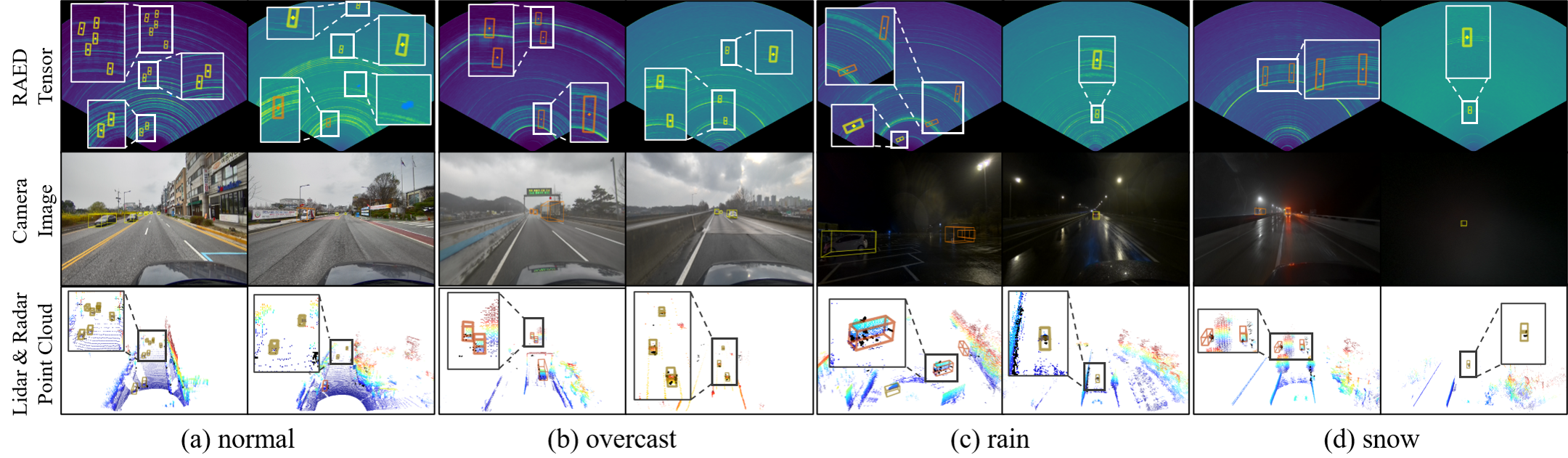}
\caption{K-Radar+ dataset visualization: eight scenes spanning the four weather conditions (a)--(d), two per condition. Top to bottom: the RAED tensor generated from the released ADC by the released SP chain (bird's-eye view with zoom-in insets), the front-left camera image, and the LiDAR point cloud overlaid with the RPC (black). Box colors: Sedan (yellow), Bus-or-Truck (orange), Pedestrian (blue).}
\label{fig:dataset}
\end{figure*}

K-Radar+ synchronously acquires: raw ADC from a 79\,GHz MIMO 4D imaging radar (AFI921~\cite{afi921}; 12\,TX $\times$ 16\,RX $=$ 192 virtual channels on a $39.5\times43.5\,\lambda$ aperture) together with the manufacturer's radar point cloud (RPC); a near-range OS1-128 and a far-range OS2-64 LiDAR~\cite{os1,os2}; surround cameras on all four sides, the front pair forming a stereo rig; an event camera; RTK-GPS; and an IMU. Each radar frame is an ADC cube $X$ of shape $(N_s, N_c, N_{\mathrm{sa}} \times N_{rx}) = (2048, 64, 4 \times 16)$---$N_s$ samples per chirp (fast time), $N_c$ chirps (slow time), and the physical channels of the $N_{\mathrm{sa}} = 4$ time-division multiple-access (TDMA) sub-arrays $\times$ $N_{rx} = 16$ RX. Each sub-array carries $N_{\mathrm{tx/sa}} = 3$ TX, which fixes the number of virtual channels at $N_v = N_{\mathrm{tx/sa}} \times N_{\mathrm{sa}} \times N_{rx} = 3 \times 4 \times 16 = 192$. The cube is released together with the $\lambda$-unit antenna-array coordinates $(Y_v, Z_v)$ and the phase-calibration coefficient $c_v$ of each virtual channel $v$---together constituting the \emph{array information} that Section~\ref{sec:aim_rb} exploits. The specified angular resolution---$1.5^\circ$ in both azimuth and elevation~\cite{afi921}---is consistent with the disclosed aperture: the classical beamwidth $\theta \approx \lambda/D$~\cite{radar_fundamentals}, with $D$ the aperture extent per axis, gives $1/39.5\,\mathrm{rad} \approx 1.5^\circ$ in azimuth and $1/43.5\,\mathrm{rad} \approx 1.3^\circ$ ($< 1.5^\circ$) in elevation. The radar acquires its short-range (SR) and long-range (LR) modes simultaneously, with separate calibration coefficients released for each; all experiments in this paper use the higher-resolution SR mode. Mounting positions, output formats, and full specifications are in the technical appendix.

Phase calibration plays for the antenna array the role that intrinsic calibration plays for a camera: it is the set of per-channel complex coefficients $c_v$ that compensates the fixed phase offsets each virtual channel accumulates in hardware (feed lines, RF chains, and manufacturing tolerances). Beamforming coherently sums the channels against geometry-derived steering phases, and offsets left uncorrected corrupt this alignment and defocus the angular response---so $c_v$ must be applied before beamforming.

The complete SP chain from ADC to the RAED tensor---range/Doppler FFTs, TDMA/Doppler-division multiple-access (DDMA)~\cite{irs_ddma,tvt_ddma} de-multiplexing (demux), phase calibration, and steering-vector beamforming~\cite{beamforming}---is fully implemented and released as executable code with tutorial notebooks (technical appendix), so that every intermediate representation in Fig.~\ref{fig:pipeline} is reproducible from the released ADC.

3D object boxes over three classes (Sedan, Bus-or-Truck, Pedestrian) were annotated by human annotators using a labeling program developed specifically for K-Radar+ (technical appendix). As shown in Fig.~\ref{fig:dataset}, the recordings span four weather conditions: Normal, Overcast, Rain, and Snow. They are organized into two acquisition sessions: session A, acquired in the standard mounting, and session B, acquired with the sensor rolled by $180^\circ$ to realize a modified antenna configuration (Section~\ref{sec:exp_hw}). The full session and sequence list is provided in the technical appendix.

\subsection{\FDRAIN{} Overview}
\label{sec:4drain}

\FDRAIN{} is a single differentiable pipeline from the raw ADC cube to 3D boxes, composed of the Learnable Signal Processing (LSP) front-end, the proposed Array-Informed Neural Beamforming (\AINB{}) with its Residual Steering (\RS{}) submodule, and a Polar To Cartesian (\PTC{}) stage with a detection head:
\begin{equation}
X \;\xrightarrow{\ \mathrm{LSP}\ }\; s \;\xrightarrow{\ \AINB{}\,+\,\RS{}\ }\; P \;\xrightarrow{\ \PTC{}\,+\,\mathrm{head}\ }\; \mathcal{B},
\label{eq:pipeline}
\end{equation}
where $X$ is the raw ADC cube of Section~\ref{sec:dataset}; $s$ is the per-channel complex range-Doppler (RD) tensor; $P$ is the range-azimuth-elevation-Doppler (RAED) tensor beamformed by \AINB{} (Section~\ref{sec:aim_rb}); and $\mathcal{B}$ is the set of predicted 3D boxes. Learnable operations interleave with parameter-free ones all along this chain, yet every stage is differentiable, so \FDRAIN{} trains end-to-end. One principle governs the design: verified array physics is \emph{injected} as parameter-free operations (the physical path of \AINB{}), while learning is granted only to the front-end (i.e., LSP) and to a residual that starts exactly at zero on top of the physical solution (i.e., \RS{}).

\emph{LSP}, the front-end from the raw ADC to the complex RD tensor, is adopted from ADCNet~\cite{adcnet} (learnable windows and DFT matrices with the perturbed-DFT initialization). Sharing the front-end with prior ADC-input networks makes every gain of \FDRAIN{} attributable to how the angles are formed from the RD tensor---the stage where the array information enters. The output of LSP is the per-channel complex RD tensor $s$ of shape $(1024, 64, 4 \times 16)$: one-sided range bins $r$, the per-sub-array 64-bin Doppler axis $d$, and the physical channels $(\mathrm{sa}, \mathrm{rx})$.

\emph{\PTC{}} first aggregates the RAED tensor $P$ over elevation and Doppler into a two-channel polar range-azimuth (RA) map $\mathrm{RA} \in \mathbb{R}^{2 \times N_r \times N_\theta}$---a total-power and a moving-target-indication (MTI)~\cite{mti,radar_fundamentals} power channel in dB---a design that eases the perception of dynamic objects while keeping memory low. A polar CNN encoder then downsamples range and azimuth, a precomputed fixed-grid bilinear resampling converts the polar features to a Cartesian bird's-eye-view (zero learnable parameters in the transform), and a BEV neck feeds an anchor-based detection head. The head is a standard anchor-based head~\cite{complexyolo} (focal classification, SmoothL1 box regression, direction classification); implementation details of LSP, \PTC{}, and the head are provided in the technical appendix.

\subsection{\AINB{} and \RS{}}
\label{sec:aim_rb}

\emph{\AINB{}} is a differentiable beamforming module that consumes the TDMA/DDMA multiplexing pattern and the array information---the per-channel phase calibration $c_v$ and the antenna-array coordinates $(Y_v, Z_v)$, all released with K-Radar+---as explicit inputs. Its physical path is parameter-free and performs three steps. First, TDMA/DDMA demux: the 12 TX operate as the $N_{\mathrm{sa}} = 4$ sub-arrays of $N_{\mathrm{tx/sa}} = 3$ TX that transmit in alternating time slots (TDMA); within a sub-array, the three TX transmit \emph{simultaneously} with per-chirp phase increments of $0^\circ$, $90^\circ$, and $180^\circ$ (DDMA)~\cite{irs_ddma,tvt_ddma}, which shift each TX's return to a known Doppler offset so that simultaneous transmitters remain separable without spending additional time slots. On the per-sub-array 64-bin Doppler axis the three components thus appear offset by $0$, $16$, and $32$ bins---the axis divides into four 16-bin blocks, three of which carry the sub-array's TX components---and \AINB{} gathers the RD component of every virtual channel $v = (\mathrm{sa}, \mathrm{tx}, \mathrm{rx})$, yielding $\tilde{s}$ of shape $(1024, 16, 3 \times 4 \times 16)$ over the $N_v = 192$ virtual channels, by this rule:
\begin{equation}
\tilde{s}_v(r, d) = c_v \, s_{\mathrm{sa}(v),\mathrm{rx}(v)}\big(r, (d + 16\,\mathrm{tx}(v)) \bmod 64\big).
\label{eq:demux}
\end{equation}
Second, the released per-channel phase calibration $c_v$ in Eq.~\eqref{eq:demux} corrects the hardware phase offsets.

Third, \AINB{} forms azimuth-elevation power by Bartlett beamforming~\cite{bartlett} over steering vectors built from the released antenna-array coordinates $(Y_v, Z_v)$:
\begin{gather}
a_v(\theta, \phi) = \exp\!\big({-j 2\pi (Y_v u_y + Z_v u_z)}\big), \label{eq:steering}\\
u_y = -\sin\theta\cos\phi, \qquad u_z = \sin\phi, \label{eq:angles}\\
P(r, d, \theta, \phi) = \Big\lvert \textstyle\sum_{v} \tilde{s}_v(r, d) \, w_v(\theta, \phi) \Big\rvert^{2}, \label{eq:bartlett}
\end{gather}
with $w_v = a_v$ in the physics-only setting; $P$ of Eq.~\eqref{eq:bartlett} is the RAED tensor that \PTC{} consumes (Section~\ref{sec:4drain}). Every constant---demux indices, $c_v$, $(Y_v, Z_v)$, and the \emph{steering basis}, i.e., the steering vectors $a_v(\theta, \phi)$ assembled over all evaluated directions---is registered as a buffer: the physical path of \AINB{} has \emph{exactly zero} learnable parameters. Injecting the physics this way, instead of asking the network to relearn it, is what the ablation in Section~\ref{sec:exp_ablation} isolates as the contribution of the physical injection.

\emph{\RS{}}, the learned submodule of \AINB{}, learns a residual steering weight on top of the frozen steering basis:
\begin{equation}
w_v(\theta,\phi) = a_v(\theta,\phi) + \Delta w_v(\theta,\phi),
\label{eq:rb}
\end{equation}
\begin{equation}
\Delta w_v(\theta,\phi) = \Delta W_v(\theta,\phi) + g \cdot \mathrm{MLP}\big(\mathrm{posenc}(Y_v, Z_v)\big),
\label{eq:rb_decomp}
\end{equation}
where $\Delta W \in \mathbb{C}^{192 \times N_\theta \times N_\phi}$ is a free complex correction over (virtual channel $\times$ azimuth $\times$ elevation), the MLP term expresses spatially smooth corrections as a function of the antenna-array coordinates through the positional encoding $\mathrm{posenc}$~\cite{nerf,fourier_feature}, and both $\Delta W$ and the scalar gate $g$ are initialized to \emph{exactly zero}. At initialization, therefore, \FDRAIN{}'s beamforming is numerically identical to the physical solution, and learning is responsible only for the departure that the physics does not explain.

Once trained, $\Delta W$ is a fixed tensor applied identically to every frame: it does not adapt to the scene at inference. The learned residual therefore acts as a small, \emph{static} refinement of the steering weights---a slight further sharpening of the mainlobe and a mild reshaping of the sidelobes relative to the physical pattern (visualized in the technical appendix)---rather than the per-frame adaptive nulling of data-adaptive beamformers that recompute their weights from each frame. Because the residual is zero-initialized and removable, learning touches angle formation without ever detaching it from the physical anchor (Sections~\ref{sec:exp_hw} and~\ref{sec:exp_ablation}).

Where the array knowledge lives is what separates \AINB{} from the prior ADC front-ends of Section~\ref{sec:related_networks}: there it is absorbed implicitly into free weights, whereas \AINB{} keeps it exact, frozen, and external---a zero-parameter module consuming explicit inputs---while \RS{} confines all learning to a residual that starts at zero. Angle formation therefore begins exactly at the verified physical solution and remains editable after training: if the antenna configuration changes by a rigid transform, applying that transform to the antenna-array coordinates re-aligns the steering basis to the new hardware while every learned component (LSP, \RS{}, \PTC{}) remains untouched. Section~\ref{sec:exp_hw} verifies this on real data acquired with the radar physically rolled by $180^\circ$.

\section{Experiments}
\label{sec:experiments}

\begin{table*}[t]
\centering
\small
\setlength{\tabcolsep}{2.3pt}
\begin{tabular}{cllccccc}
\toprule
Sensor & Input data & Network & Total & Normal & Overcast & Rain & Snow \\
\midrule
\multirow{2}{*}{C}
 & Image  & CaDDN~\cite{caddn}       & 27.96/31.14 & 48.61/50.60 & 19.99/24.62 & 3.44/4.61 & 14.33/16.03 \\
 & Image  & BEVDepth~\cite{bevdepth} & 26.50/29.48 & 49.95/51.83 & 18.17/22.29 & 2.26/2.74 & 9.28/11.78 \\
\midrule
\multirow{3}{*}{L}
 & LPC & PointPillars~\cite{pointpillars} & 40.99/45.62 & 60.68/64.56 & 36.62/41.63 & 22.22/31.95 & 10.23/11.71 \\
 & LPC & PV-RCNN~\cite{pvrcnn}     & 45.55/49.05 & \textbf{68.64/70.68} & 40.09/44.06 & 28.92/33.07 & 26.51/29.39 \\
 & LPC & PV-RCNN++~\cite{pvrcnnpp} & 44.84/48.00 & 67.58/70.56 & 39.30/43.36 & 29.86/32.98 & 24.14/26.41 \\
\midrule
\multirow{10}{*}{4DR}
 & RPC & PointPillars~\cite{pointpillars} & 39.45/43.34 & 38.13/38.94 & 37.39/42.54 & \textbf{29.89/38.48} & \textbf{54.11}/54.68 \\
 & RPC & RadarPillars~\cite{radarpillars} & 40.72/44.36 & 42.18/43.03 & 37.86/42.86 & 21.86/26.96 & 46.03/48.49 \\
 & RAED-1\%  & RTNH~\cite{kradar} & 22.98/25.02 & 37.28/37.86 & 16.53/19.10 & 10.12/13.18 & 17.66/19.90 \\
 & RAED-5\%  & RTNH~\cite{kradar} & 28.53/31.29 & 43.41/45.11 & 21.23/24.67 & 21.82/25.93 & 28.66/30.03 \\
 & RAED-10\% & RTNH~\cite{kradar} & 28.25/31.23 & 42.42/43.90 & 21.66/25.31 & 19.21/22.88 & 23.42/23.94 \\
 & RA & FFTRadNet~\cite{fftradnet}   & 40.54/45.63 & 61.48/63.86 & 35.37/42.32 & 9.44/14.73 & 50.65/57.51 \\
 & RA & TransRadar~\cite{transradar} & 34.68/39.80 & 56.59/58.51 & 28.36/34.88 & 21.19/29.45 & 17.22/24.65 \\
 & RA & AdaRadar~\cite{adaradar}     & 34.84/40.14 & 48.66/51.30 & 30.22/37.33 & 10.18/14.83 & 28.20/34.22 \\
 & ADC & ADCNet~\cite{adcnet} & 35.84/40.73 & 49.27/51.42 & 31.57/38.30 & 9.75/12.00 & 32.30/37.89 \\
 & ADC & \textbf{\FDRAIN{} (ours)} & \textbf{47.72/52.38} & 57.63/60.64 & \textbf{44.61/50.40} & 27.98/36.39 & 53.47/\textbf{61.93} \\
\bottomrule
\end{tabular}
\caption{Comparison with camera, LiDAR, and 4D radar networks on the sequence-level K-Radar+ test split. Each result cell reports ${\rm mAP}_{3D}$\,/\,${\rm mAP}_{BEV}$ (in \%) at IoU 0.3, averaged over the two classes. Qualitative results are provided in the technical appendix. Bold marks the best result per column for each metric.}
\label{tab:main}
\end{table*}

\subsection{Experiment Setup and Metric}
\label{sec:exp_setup}

All experiments use the two majority classes of K-Radar+, Sedan and Bus-or-Truck. The dataset is divided at the sequence level into train and test splits preserving the per-session and per-weather marginals ($66$ train / $30$ test sequences; $23{,}723$ / $11{,}399$ labeled frames). For session B---acquired with the sensor rolled by $180^\circ$ (Section~\ref{sec:dataset})---\FDRAIN{} consumes the sign-flipped antenna-array coordinates $(-Y_v, -Z_v)$ in \AINB{}, so a single network is trained aware of both antenna configurations; the baselines, which cannot consume antenna coordinates, instead train on session-B radar data aligned to the standard mounting by flipping the sign of its azimuth and elevation angles. Section~\ref{sec:exp_hw} probes this awareness directly.

Following the protocol of the prior work K-Radar~\cite{kradar}, we report ${\rm mAP}_{3D}$ and ${\rm mAP}_{BEV}$ (both in \%) at IoU 0.3, evaluated within $x \in [0, 72]$\,m (forward), $y \in [-16, +16]$\,m (positive to the left), and $z \in [-3.0, +6.6]$\,m, averaged over the two classes.

For the input notation of Table~\ref{tab:main}: LPC denotes the LiDAR point cloud (the far-range Ouster OS2-64); RAED-$N$\% denotes the sparse RAED tensor that keeps only the top $N$\% of cells by power (percentile selection), following RTNH~\cite{kradar,e_kradar}; and Image denotes monocular front-left camera input. RPC rows consume the manufacturer's point cloud (Section~\ref{sec:dataset}).

For fairness, the batch size, learning rate, and the number of training epochs are fixed across \emph{all} experiments (batch 8, learning rate $10^{-3}$ with a cosine schedule, 10 epochs).

\subsection{Comparison of \FDRAIN{} to Radar Networks}
\label{sec:exp_radar}

Table~\ref{tab:main} compares \FDRAIN{} with representative radar networks at each representation level, trained on K-Radar+ under the fixed recipe: PointPillars~\cite{pointpillars} (with the View-of-Delft per-point $(x, y, z, \mathrm{pw}, \mathrm{dop})$ encoding~\cite{vod}) and RadarPillars~\cite{radarpillars} on the manufacturer-provided RPC, RTNH~\cite{kradar} on the sparse RAED tensor at three densities, the RA-input FFTRadNet~\cite{fftradnet}, TransRadar~\cite{transradar}, and AdaRadar~\cite{adaradar}, and the ADC-input ADCNet~\cite{adcnet}. Among all evaluated radar networks, \FDRAIN{} performs best: $47.72$ ${\rm mAP}_{3D}$, a margin of $+7.0\%$ over the strongest prior radar network (RadarPillars), consistent with the combination of pre-threshold information and the explicit injection of array physics. The contrast is sharpest under Rain, where the learned-front-end networks (e.g., FFTRadNet and ADCNet) drop toward single digits while \FDRAIN{} sustains $27.98$---explicit physical beamforming appears most valuable precisely where clutter corrupts a learned front-end.

\subsection{Comparison of \FDRAIN{} to Other Modalities}
\label{sec:exp_modality}

Table~\ref{tab:main} also includes the monocular camera detectors CaDDN~\cite{caddn} and BEVDepth~\cite{bevdepth} and LiDAR detectors (PointPillars~\cite{pointpillars}, PV-RCNN~\cite{pvrcnn}, and PV-RCNN++~\cite{pvrcnnpp}) on the same split. \FDRAIN{} ($47.72$) surpasses every LiDAR total (best $45.55$, PV-RCNN) and every camera total (best $27.96$, CaDDN), and the per-weather breakdown follows sensor physics: under Normal the strongest LiDAR leads ($68.64$ vs.\ $57.63$); under Overcast---cloudy conditions recorded after rain or snowfall, where wet surfaces suppress part of the LiDAR returns---\FDRAIN{} is the best model overall ($44.61$ vs.\ $40.09$ for the best LiDAR); under Rain the leading radar network (PointPillars on the RPC, $29.89$) and the strongest LiDAR (PV-RCNN++, $29.86$) are on par, slightly ahead of \FDRAIN{} ($27.98$), while the cameras collapse (best $3.44$); and under Snow the radar modality dominates outright---PointPillars on the RPC ($54.11$), \FDRAIN{} ($53.47$), and FFTRadNet ($50.65$) all surpass the best LiDAR ($26.51$) and the best camera ($14.33$). That the point-cloud input remains competitive under precipitation suggests that clutter and sidelobe energy---suppressed by the manufacturer's processing chain before the point cloud is formed---partially offset the information advantage of the pre-threshold representations; clutter-robust upstream learning remains open.

\subsection{Antenna Awareness under a Modified Configuration}
\label{sec:exp_hw}

\begin{figure}[t!]
\centering
\includegraphics[width=0.98\columnwidth]{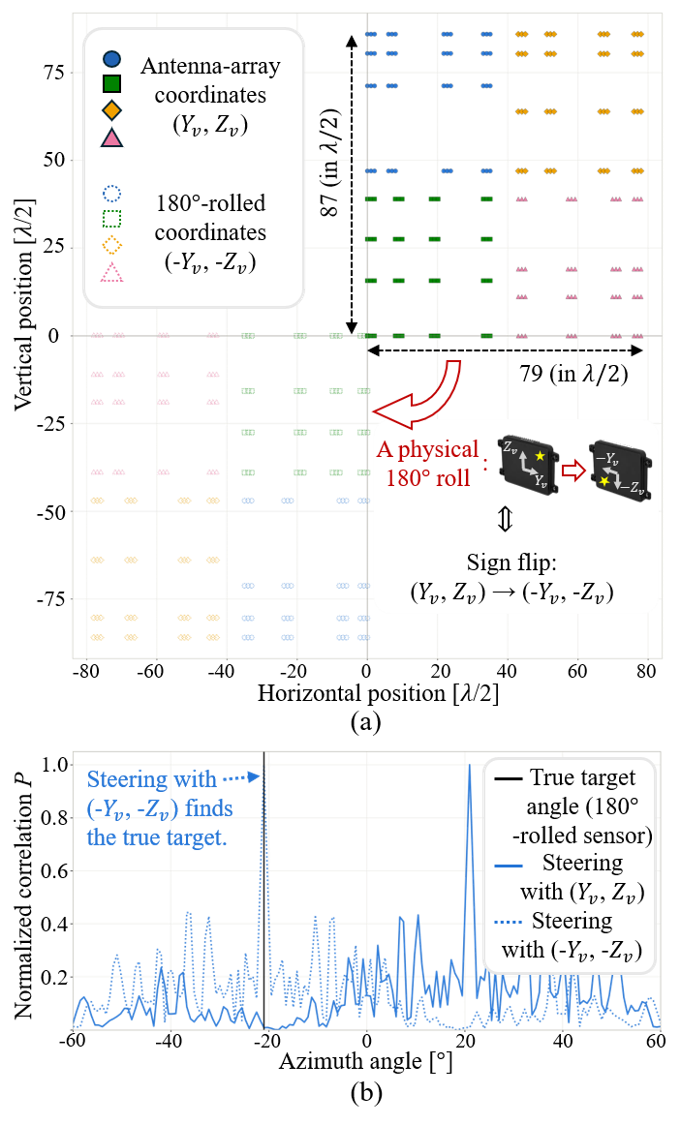}
\caption{Antenna awareness under a rolled mounting. (a) Rolling the sensor by $180^\circ$ (inset; the star marks the same element) maps the antenna-array coordinates $(Y_v, Z_v)$ (filled markers; shapes and colors denote the four radio-frequency integrated circuits, RFICs) to $(-Y_v, -Z_v)$ (hollow markers). The configuration shown is illustrative; the actual coordinates are provided under a research agreement (technical appendix). (b) The RAED tensor $P$ for a simulated target observed by the rolled array, visualized along azimuth: steering with $(Y_v, Z_v)$ (solid) lands at the mirrored angle, away from the true target (black line); steering with $(-Y_v, -Z_v)$ (dotted) re-aligns the peak.}
\label{fig:antenna}
\end{figure}

Session B was acquired with the radar mounted \emph{rolled by $180^\circ$} (Section~\ref{sec:dataset}); as illustrated in Fig.~\ref{fig:antenna}, the roll corresponds to the rigid transform $(Y_v, Z_v) \rightarrow (-Y_v, -Z_v)$ of the antenna-array coordinates, and the single \FDRAIN{} of Table~\ref{tab:main} serves both mountings by switching only this coordinate input (Section~\ref{sec:exp_setup}). To probe how deeply the trained network depends on that input, we evaluate it on the session-B test set under the settings of Table~\ref{tab:hw}: (a) the session-A coordinates $(Y_v, Z_v)$ substituted for session B (mismatched basis); (b)--(b$''$) the coordinates kept but the intermediate output $P$ flipped along azimuth and elevation---the correction geometrically equivalent to the $180^\circ$ roll (technical appendix)---with \RS{} disabled (b), with the trained \RS{} kept (b$'$), and with $\Delta W$ flipped alongside (b$''$); and (c) the coordinates as trained, $(-Y_v, -Z_v)$ (the default).

Substituting the session-A coordinates collapses detection ($1.24$): under the mismatched basis, the rolled array images a target at azimuth $-\theta$ at $+\theta$ (Fig.~\ref{fig:antenna}-(b)). The antenna-array coordinates are, however, not the only valid correction point. With \RS{} disabled, the output flip is bit-identical to mirroring the steering basis---both recover $40.69$ ((b)). With the trained \RS{} kept, the flip silently evaluates the residual at mirrored angles---$\mathcal{M}_{\theta,\phi}[P(\tilde{s};\, a + \Delta w)] = P(\tilde{s};\, a^{\mathcal{M}} + \mathcal{M}_{\theta,\phi}[\Delta w])$ for the joint azimuth-elevation reflection $\mathcal{M}_{\theta,\phi}$---and collapses to $24.09$ ((b$'$)); flipping $\Delta W$ alongside restores the default \emph{exactly} ((b$''$) equals (c) to all digits; derivation and protocol in the technical appendix). Array correction is thus a \emph{consistency} property of the triple (steering basis, learned residual, output orientation): every consistent triple is numerically identical, and the antenna-array coordinates are simply the cheapest point that preserves it---one coordinate swap instead of three mirrors. \FDRAIN{}, though fully differentiable end-to-end, thus operates \emph{antenna-aware}: the explicit array information sets the operating frame of angle formation.

\begin{table}[t]
\centering
\small
\setlength{\tabcolsep}{1.2pt}
\begin{tabular}{lcccc}
\toprule
Setting & Coordinates & \begin{tabular}[c]{@{}c@{}}Az./El.\\ flip\end{tabular} & \RS{} & ${\rm mAP}_{3D/BEV}$ \\
\midrule
(a) mismatched basis & $(Y_v, Z_v)$ & \ding{55} & \checkmark & 1.24/1.24 \\
(b) output flip & $(Y_v, Z_v)$ & \checkmark & \ding{55} & 40.69/40.76 \\
(b$'$) w/ \RS{} & $(Y_v, Z_v)$ & \checkmark & \checkmark & 24.09/24.12 \\
(b$''$) + residual flip & $(Y_v, Z_v)$ & \checkmark & $\mathcal{M}_{\theta,\phi}$ & 43.26/43.26 \\
(c) as trained (default) & $(-Y_v, -Z_v)$ & \ding{55} & \checkmark & 43.26/43.26 \\
\bottomrule
\end{tabular}
\caption{Antenna awareness on the rolled mounting: session-B test performance (mAP in \%) at IoU 0.3, averaged over the two classes, all with the single trained \FDRAIN{} of Table~\ref{tab:main}. Settings (a)--(c) are defined in the text.}
\label{tab:hw}
\end{table}

\subsection{Ablation Studies}
\label{sec:exp_ablation}

Table~\ref{tab:ablation} ablates the proposed modules. Removing \RS{} (i.e., $w_v = a_v$, physics-only steering) costs $2.52$ points ($47.72 \rightarrow 45.20$ ${\rm mAP}_{3D}$), a gain that is consistently positive across training seeds (multi-seed statistics in the technical appendix). Removing \AINB{} as well leaves learnable beamforming that uses no antenna information (\RS{} goes with the steering basis)---the configuration of ADCNet~\cite{adcnet}---a further drop of $9.36$ points, showing that explicit injection of the array physics outperforms its learned replacement.

\begin{table}[t]
\centering
\small
\begin{tabular}{cccc}
\toprule
\AINB{} & \RS{} & ${\rm mAP}_{3D}$ & ${\rm mAP}_{BEV}$ \\
\midrule
\ding{55}$^{a}$ & \ding{55} & 35.84 & 40.73 \\
\checkmark$^{b}$ & \ding{55} & 45.20 & 50.00 \\
\checkmark & \checkmark & \textbf{47.72} & \textbf{52.38} \\
\bottomrule
\end{tabular}
\caption{Ablation of the proposed modules (${\rm mAP}_{3D}$ and ${\rm mAP}_{BEV}$ in \%, at IoU 0.3, averaged over the two classes). $^{a}$\,Learnable beamforming without antenna information (the ADCNet result of Table~\ref{tab:main}). $^{b}$\,Physics-only steering ($w_v = a_v$).}
\label{tab:ablation}
\end{table}

\section{Conclusion}
\label{sec:conclusion}

This paper presented two contributions under one principle---expose the array physics to learning. K-Radar+ is, to our knowledge, the first multimodal 4D radar dataset to release raw ADC with explicit array information---truly 4D imaging, a full SP chain, and labels across four weather conditions. On top of it, \FDRAIN{} injects the array information through \AINB{}'s parameter-free physical path and learns only a zero-initialized \RS{} residual, improving ${\rm mAP}_{3D}$ by $7.0\%$ over prior radar networks and performing comparably to LiDAR- and camera-based detectors. Finally, because the array information is an explicit input, a single trained \FDRAIN{} serves both the standard and the $180^\circ$-rolled mounting by switching only the antenna-array coordinates---the network is aware of the antenna configuration it operates with, an ability that networks learning angle formation implicitly cannot offer.

\noindent\textbf{Limitations.} More broadly, \FDRAIN{} is antenna-agnostic---the antenna configuration is an explicit input rather than a built-in assumption (Section~\ref{sec:exp_hw})---but not yet hardware-agnostic: waveforms and signal formats still differ across vendors. We hope this work is a first step toward \emph{hardware-agnostic} radar networks that treat those differences fully differentiably and, like camera and LiDAR models, run regardless of the specific sensor.

\section*{Acknowledgments}
This work was supported by a grant (No.~RS-2025-24535910) funded by the Ministry of Trade, Industry and Resources (MOTIR), Republic of Korea. The authors gratefully acknowledge Bitsensing Inc. \cite{afi921} for providing the 4D radar sensor and technical support.

\section*{Appendix}

This document is the technical appendix of the main paper. Appendix~\ref{app:dataset} details the K-Radar+ dataset: its acquisition sessions and sequences, the sensor suite and its mounting, the weather groups, the labeling program, and the distribution and licensing terms. Appendix~\ref{app:sp} describes the signal-processing implementation from the raw ADC to the RAED tensor, and Appendix~\ref{app:impl} the implementation details of \FDRAIN{}. Appendix~\ref{app:qualitative} presents qualitative detection results, Appendix~\ref{app:seeds} multi-seed statistics, and Appendix~\ref{app:rs_struct} the structure and the qualitative effect of the residual steering. Appendix~\ref{app:flip} derives the output-flip equivalence that underlies the antenna-awareness study of the main paper.

\appendix

\section{K-Radar+ Dataset Details}
\label{app:dataset}

\subsection{Sessions and Sequences}
\label{app:sessions}

K-Radar+ comprises $96$ sequences ($35{,}122$ labeled frames; $58.5$ minutes of driving) organized into two acquisition sessions: session A ($87$ sequences), acquired in the standard mounting, and session B ($9$ sequences), acquired with the sensor rolled by $180^\circ$ (Section~4.4 of the main paper). The sequence-level train/test split of Section~4.1 of the main paper assigns $66$ sequences ($23{,}723$ frames) to train and $30$ sequences ($11{,}399$ frames) to test, preserving the per-session marginals (A: $60/27$; B: $6/3$). The recordings cover daytime ($78$ sequences) and night ($18$) driving. Table~\ref{tab:app_sequences} lists every sequence with its duration, labeled-frame count, weather tag, time of day, and split assignment.

\subsection{Sensor Suite, Mounting, and Data Formats}
\label{app:sensors}

\begin{figure}[!ht]
\centering
\includegraphics[width=0.98\columnwidth]{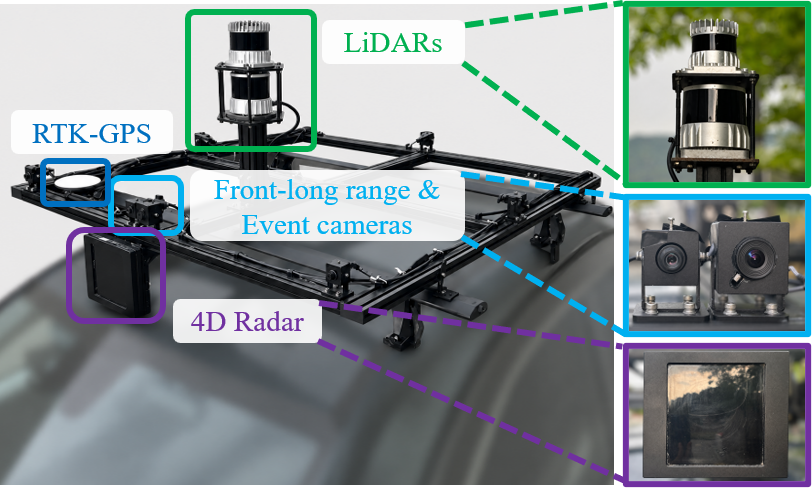}
\caption{The K-Radar+ sensor rig: the stacked near- and far-range LiDARs, the RTK-GPS antenna, the front long-range camera paired with the event camera, and the 4D radar. Insets show close-up views of each group.}
\label{fig:sensors}
\end{figure}

\begin{figure*}[!t]
\centering
\includegraphics[width=0.75\textwidth]{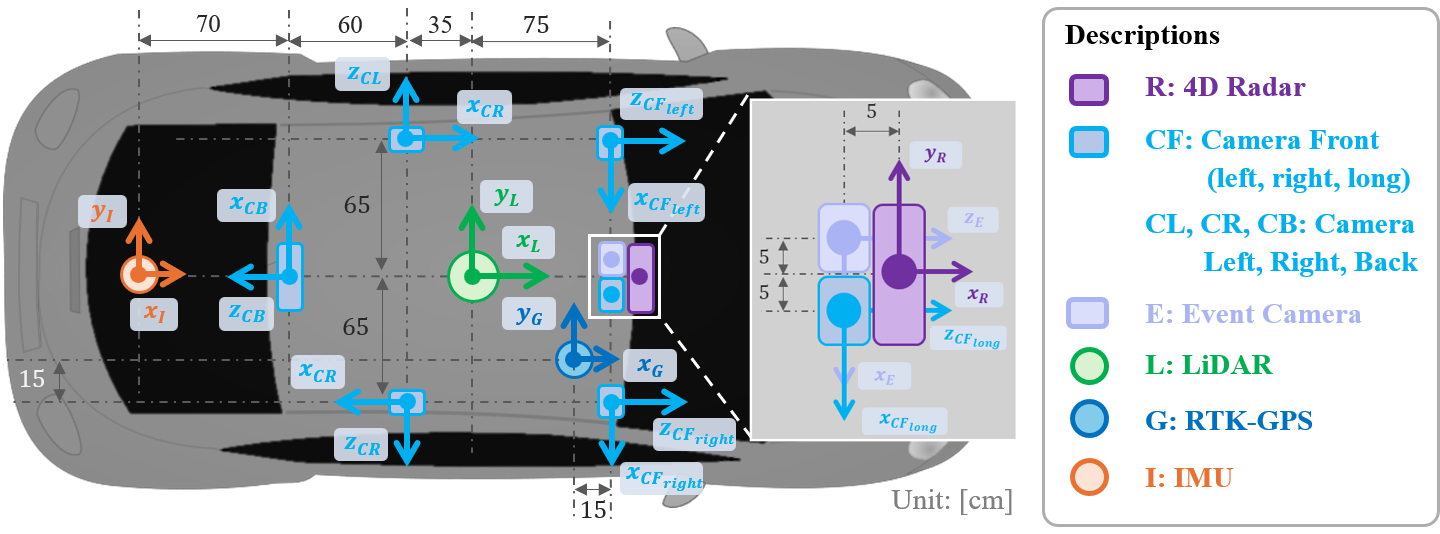}
\caption{Sensor mounting positions and per-sensor coordinate frames (top view; unit: cm). R: 4D radar; CF: front cameras (left, right, long); CL, CR, CB: left, right, and back cameras; E: event camera; L: LiDAR; G: RTK-GPS; I: IMU. The inset details the co-located front cluster---the 4D radar, the event camera, and the front long-range camera.}
\label{fig:mounting}
\end{figure*}

This section details the full sensor suite. Fig.~\ref{fig:sensors} shows the roof-mounted sensor rig, and Fig.~\ref{fig:mounting} gives the mounting position and coordinate frame of every sensor on the vehicle. Table~\ref{tab:app_sensors} lists the specification of every sensor, and Table~\ref{tab:app_modes} the waveform parameters of the radar's two operating modes. The released radar files are the int16 ADC cube $(N_s, N_c, N_{\mathrm{sa}} \times N_{rx}) = (2048, 64, 4 \times 16)$ per mode, the antenna-array coordinate table (192 virtual channels in $\lambda$ units), and the per-mode phase-calibration files; the ADC is part of the open download, while the antenna-array coordinates are provided under the research agreement of Section A.5. The radar point cloud (RPC) released alongside them is the manufacturer's product: its proprietary SP algorithm combines the outputs of the SR and LR modes into a single point cloud. All sensors share a common time base established in hardware by commercial synchronization boards (Mobiltech SC-300 v2 and SC-400)~\cite{mobiltech}, which distribute a GPS-disciplined clock and the corresponding trigger signals across the sensor suite.

\emph{Extrinsic calibration.} Starting from the mounting positions of Fig.~\ref{fig:mounting}, the sensor-to-sensor transforms were refined with a calibration program developed for K-Radar+ (Fig.~\ref{fig:calibration}): the time-synchronized LiDAR and radar measurements are overlaid in a common frame, and each transform is adjusted interactively until the point clouds agree at the centimeter level.

\begin{figure*}[!t]
\centering
\includegraphics[width=0.95\textwidth]{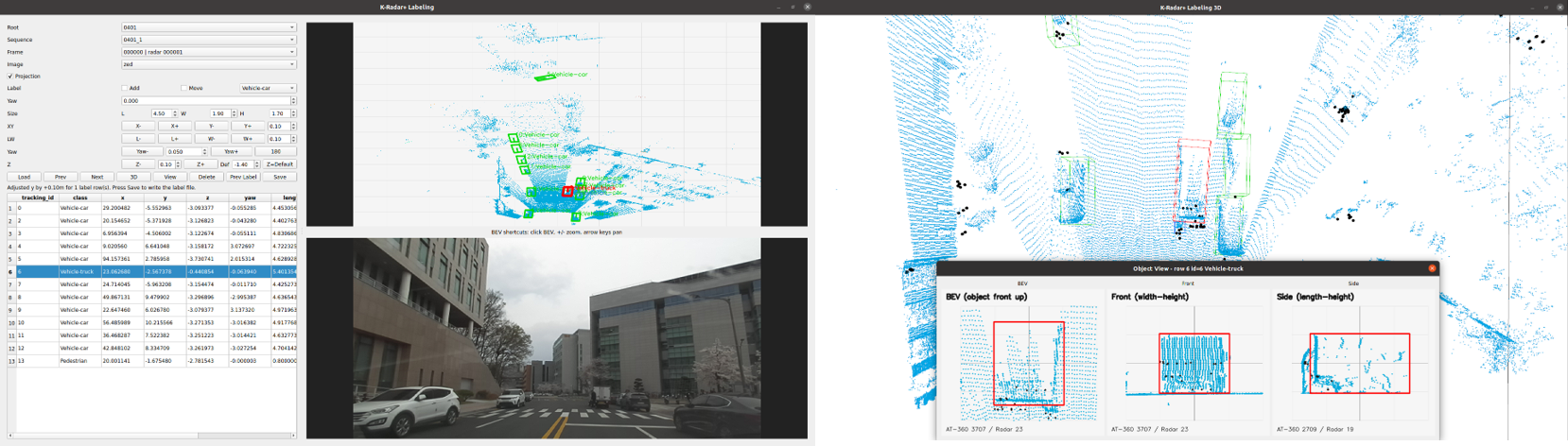}
\caption{The K-Radar+ labeling program: bird's-eye view with the synchronized camera image (left) and the 3D view (right). The per-object view crops the selected box in bird's-eye, front, and side projections.}
\label{fig:labeling}
\end{figure*}

\begin{figure}[!t]
\centering
\includegraphics[width=0.92\columnwidth]{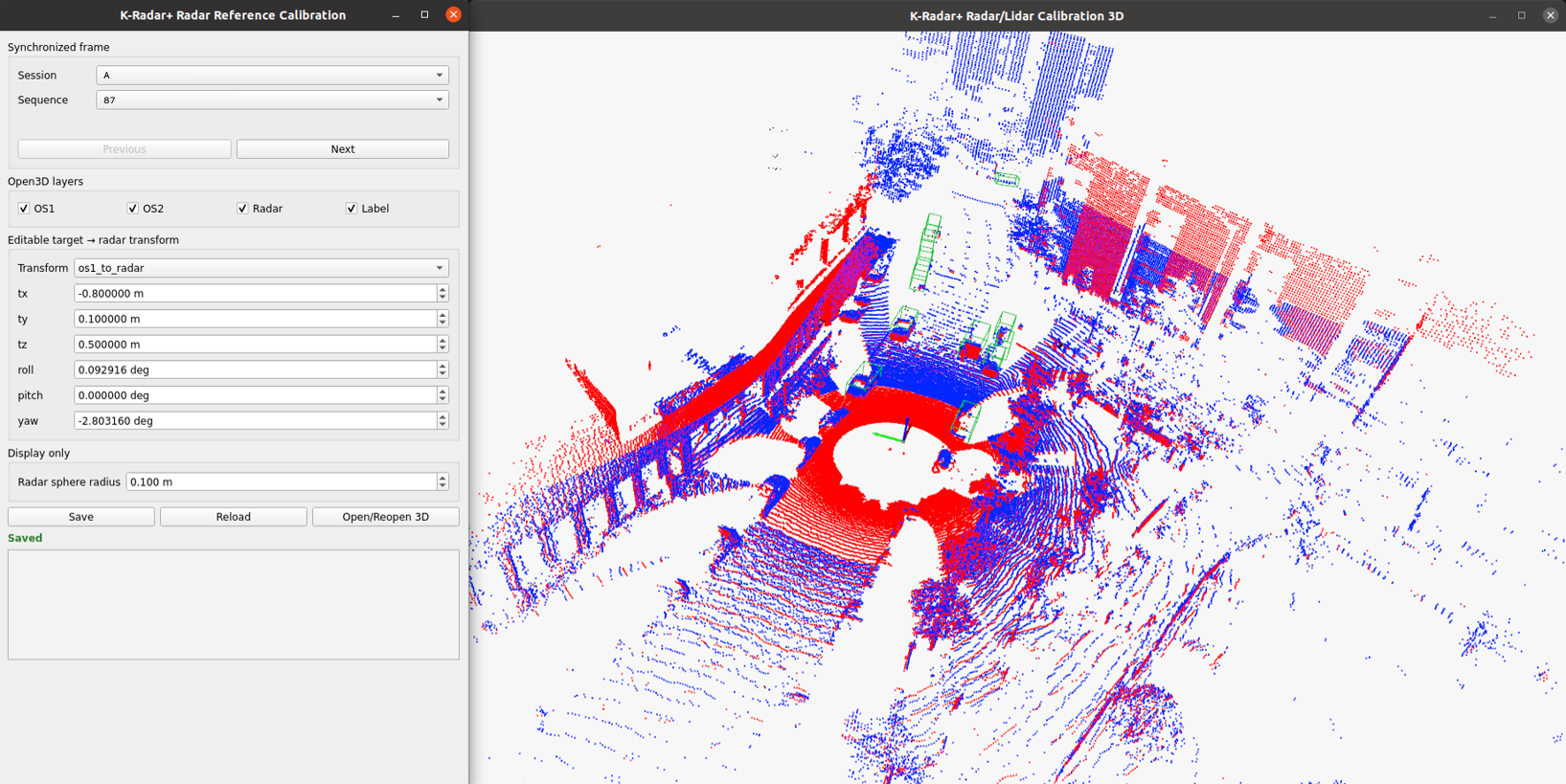}
\caption{The K-Radar+ calibration program, showing the overlaid point clouds in the full scene and in a zoomed view.}
\label{fig:calibration}
\end{figure}

\begin{table*}[!t]
\centering
\footnotesize
\setlength{\tabcolsep}{5pt}
\begin{tabular}{clrrllc}
\toprule
S. & \# & Dur.~[s] & Frames & Weather & Time & Split \\
\midrule
A & 1 & 29.0 & 290 & rain & night & train \\
A & 2 & 28.8 & 288 & rain & night & train \\
A & 3 & 39.0 & 390 & rain & night & test \\
A & 4 & 26.8 & 268 & rain & night & train \\
A & 5 & 22.2 & 222 & rain & night & test \\
A & 6 & 38.7 & 387 & rain & night & test \\
A & 7 & 57.8 & 578 & snow & night & train \\
A & 8 & 41.1 & 411 & snow & night & train \\
A & 9 & 52.1 & 521 & snow & night & train \\
A & 10 & 37.8 & 378 & snow & night & test \\
A & 11 & 37.6 & 376 & rain & night & train \\
A & 12 & 36.6 & 366 & rain & night & train \\
A & 13 & 36.0 & 360 & rain & night & train \\
A & 14 & 37.5 & 375 & rain & night & train \\
A & 15 & 40.2 & 402 & snow & night & train \\
A & 16 & 16.5 & 165 & snow & night & test \\
A & 17 & 26.0 & 260 & snow & night & train \\
A & 18 & 33.4 & 334 & snow & night & train \\
A & 19 & 44.8 & 448 & normal & day & test \\
A & 20 & 54.2 & 542 & overcast & day & train \\
A & 21 & 47.5 & 475 & overcast & day & test \\
A & 22 & 51.1 & 511 & normal & day & test \\
A & 23 & 45.7 & 457 & overcast & day & train \\
A & 24 & 42.1 & 421 & overcast & day & test \\
A & 25 & 45.8 & 458 & overcast & day & train \\
A & 26 & 34.1 & 341 & overcast & day & train \\
A & 27 & 13.4 & 134 & overcast & day & train \\
A & 28 & 45.7 & 457 & overcast & day & train \\
A & 29 & 22.4 & 224 & overcast & day & train \\
A & 30 & 59.9 & 599 & overcast & day & train \\
A & 31 & 55.1 & 551 & overcast & day & train \\
A & 32 & 29.9 & 299 & overcast & day & test \\
A & 33 & 37.7 & 377 & overcast & day & test \\
A & 34 & 15.3 & 153 & overcast & day & train \\
A & 35 & 42.0 & 420 & overcast & day & test \\
A & 36 & 46.7 & 467 & overcast & day & train \\
A & 37 & 47.2 & 472 & overcast & day & test \\
A & 38 & 27.3 & 273 & overcast & day & train \\
A & 39 & 45.9 & 459 & overcast & day & test \\
A & 40 & 52.1 & 521 & normal & day & test \\
A & 41 & 25.4 & 254 & normal & day & train \\
A & 42 & 22.2 & 222 & overcast & day & test \\
A & 43 & 43.6 & 436 & overcast & day & train \\
A & 44 & 39.1 & 391 & overcast & day & train \\
A & 45 & 41.5 & 415 & overcast & day & test \\
A & 46 & 25.2 & 252 & overcast & day & train \\
A & 47 & 57.7 & 577 & overcast & day & train \\
A & 48 & 52.4 & 524 & overcast & day & train \\
\bottomrule
\end{tabular}
\begin{tabular}{clrrllc}
\toprule
S. & \# & Dur.~[s] & Frames & Weather & Time & Split \\
\midrule
A & 49 & 18.6 & 186 & overcast & day & test \\
A & 50 & 20.8 & 208 & overcast & day & train \\
A & 51 & 17.8 & 178 & overcast & day & train \\
A & 52 & 28.6 & 286 & overcast & day & train \\
A & 53 & 29.2 & 292 & overcast & day & test \\
A & 54 & 32.6 & 326 & overcast & day & test \\
A & 55 & 21.9 & 219 & overcast & day & train \\
A & 56 & 14.6 & 146 & overcast & day & test \\
A & 57 & 18.0 & 180 & overcast & day & train \\
A & 58 & 42.4 & 424 & overcast & day & train \\
A & 59 & 29.7 & 297 & overcast & day & train \\
A & 60 & 12.9 & 129 & overcast & day & train \\
A & 61 & 53.0 & 530 & overcast & day & train \\
A & 62 & 43.3 & 433 & overcast & day & train \\
A & 63 & 28.6 & 286 & overcast & day & test \\
A & 64 & 18.0 & 180 & overcast & day & train \\
A & 65 & 47.6 & 476 & overcast & day & train \\
A & 66 & 49.4 & 494 & overcast & day & train \\
A & 67 & 47.9 & 479 & overcast & day & test \\
A & 68 & 46.1 & 461 & overcast & day & train \\
A & 69 & 40.3 & 403 & overcast & day & train \\
A & 70 & 16.2 & 162 & overcast & day & train \\
A & 71 & 39.1 & 391 & overcast & day & test \\
A & 72 & 35.2 & 352 & overcast & day & train \\
A & 73 & 47.1 & 471 & overcast & day & train \\
A & 74 & 29.0 & 290 & overcast & day & train \\
A & 75 & 25.5 & 255 & overcast & day & test \\
A & 76 & 49.3 & 493 & overcast & day & train \\
A & 77 & 37.8 & 378 & overcast & day & train \\
A & 78 & 36.3 & 363 & overcast & day & train \\
A & 79 & 41.7 & 417 & overcast & day & train \\
A & 80 & 47.6 & 476 & overcast & day & test \\
A & 81 & 57.3 & 573 & overcast & day & test \\
A & 82 & 23.5 & 235 & overcast & day & train \\
A & 83 & 20.1 & 201 & overcast & day & train \\
A & 84 & 21.5 & 215 & overcast & day & train \\
A & 85 & 35.4 & 354 & overcast & day & train \\
A & 86 & 40.9 & 409 & overcast & day & train \\
A & 87 & 44.5 & 445 & normal & day & train \\
B & 1 & 34.9 & 349 & normal & day & train \\
B & 2 & 35.1 & 351 & normal & day & test \\
B & 3 & 7.6 & 76 & normal & day & train \\
B & 4 & 42.8 & 428 & normal & day & train \\
B & 5 & 39.4 & 394 & normal & day & train \\
B & 6 & 68.9 & 689 & normal & day & test \\
B & 7 & 54.9 & 549 & normal & day & train \\
B & 8 & 32.5 & 325 & normal & day & train \\
B & 9 & 36.7 & 367 & normal & day & test \\
\bottomrule
\end{tabular}
\caption{Complete sequence list of K-Radar+ ($96$ sequences). S.: session; \#: per-session sequence index; Dur.: duration; Frames: labeled frames; Split: train/test assignment of Section~4.1 of the main paper.}
\label{tab:app_sequences}
\end{table*}

\begin{table*}[t]
\centering
\footnotesize
\setlength{\tabcolsep}{4pt}
\begin{tabular}{lllllcc}
\toprule
Sensor & Model & Output data & Resolution & \begin{tabular}[c]{@{}c@{}}Max.\\ range\end{tabular} & \begin{tabular}[c]{@{}c@{}}FOV\\ (azi., ele.)\end{tabular} & Rate \\
\midrule
4D radar (SR mode) & AFI921 & \begin{tabular}[c]{@{}l@{}}ADC cube\\ $(N_s, N_c, N_{\mathrm{sa}}\!\times\!N_{rx})$\end{tabular} & \begin{tabular}[c]{@{}l@{}}$0.1$\,m, $1.5^\circ$, $1.5^\circ$,\\ $0.13$\,m/s\end{tabular} & $102.3$\,m & $120^\circ$, $30^\circ$ & $10$\,Hz \\
4D radar (LR mode) & AFI921 & \begin{tabular}[c]{@{}l@{}}ADC cube\\ $(N_s, N_c, N_{\mathrm{sa}}\!\times\!N_{rx})$\end{tabular} & \begin{tabular}[c]{@{}l@{}}$0.4$\,m, $1.5^\circ$, $1.5^\circ$,\\ $0.13$\,m/s\end{tabular} & $409.2$\,m & $60^\circ$, $30^\circ$ & $10$\,Hz \\
LiDAR (far-range) & OS2-64 & $131{,}072$ 3D points & $0.1$\,cm, $0.18^\circ$, $0.35^\circ$ & $240$\,m & $360^\circ$, $22.5^\circ$ & $10$\,Hz \\
LiDAR (near-range) & OS1-128 & $262{,}144$ 3D points & $0.1$\,cm, $0.18^\circ$, $0.35^\circ$ & $120$\,m & $360^\circ$, $45^\circ$ & $10$\,Hz \\
Camera ($\times 5$, surround) & \begin{tabular}[c]{@{}l@{}}SG3S-ISX031C-\\ GMSL2F-H100F1A\end{tabular} & $1920\times1536$ images & $1920\times1536$ pixels & --- & $100^\circ$, $78^\circ$ & $30$\,Hz \\
\begin{tabular}[c]{@{}l@{}}Camera ($\times 1$,\\ front long-range)\end{tabular} & \begin{tabular}[c]{@{}l@{}}SG3S-ISX031C-\\ GMSL2F-H30X\end{tabular} & $1920\times1536$ images & $1920\times1536$ pixels & --- & $30^\circ$, $24^\circ$ & $30$\,Hz \\
Event camera & SE1-S4-USB & async.\ event stream & $1280\times720$ pixels & --- & $110^\circ$, $58^\circ$ & $20$\,MEvents/s \\
RTK-GPS & \begin{tabular}[c]{@{}l@{}}Swift Navigation\\ Duro\end{tabular} & \begin{tabular}[c]{@{}l@{}}latitude, longitude,\\ altitude\end{tabular} & \begin{tabular}[c]{@{}l@{}}$0.010$\,m $+\,1$\,ppm (horiz.)\\ $0.015$\,m $+\,1$\,ppm (vert.)\end{tabular} & --- & --- & $1$\,Hz \\
IMU & built-in MEMS & 6-axis inertial data & --- & --- & --- & $100$\,Hz \\
\bottomrule
\end{tabular}
\caption{Specification of the K-Radar+ sensor suite; the radar is the AFI921~\cite{afi921} and the LiDARs are the Ouster OS2-64~\cite{os2} and OS1-128~\cite{os1}. Resolutions are listed as range, azimuth, elevation, and Doppler where applicable; ``---'' marks quantities that do not apply. For the radar, the maximum range is the unambiguous range set by the range-bin size.}
\label{tab:app_sensors}
\end{table*}

\begin{table}[t]
\centering
\small
\setlength{\tabcolsep}{3pt}
\begin{tabular}{lcccccc}
\toprule
Mode & \begin{tabular}[c]{@{}c@{}}Band-\\ width\end{tabular} & $T_c$ & \begin{tabular}[c]{@{}c@{}}Range\\ bin\end{tabular} & $R_{\max}$ & \begin{tabular}[c]{@{}c@{}}Azimuth\\ FOV\end{tabular} & FPS \\
\midrule
SR & $1.5$\,GHz & $59.584\,\mu$s & $0.1$\,m & $102.3$\,m & $\pm 60^\circ$ & $10.0$ \\
LR & $375$\,MHz & $53.2\,\mu$s & $0.4$\,m & $409.2$\,m & $\pm 30^\circ$ & $10.0$ \\
\bottomrule
\end{tabular}
\caption{Waveform parameters of the radar's two operating modes. $T_c$ and $R_{\max}$ are the chirp duration and the maximum range, respectively. FPS is measured on the recordings.}
\label{tab:app_modes}
\end{table}

\subsection{Weather Groups}
\label{app:weather}

Each sequence carries one of four weather tags assigned at collection time---normal, overcast, rain, and snow---and these tags are used directly as the four evaluation groups of the main paper. Overcast denotes cloudy conditions recorded after rain or snowfall, where wet road surfaces suppress part of the LiDAR returns (Section~4.3 of the main paper). Rain and snow follow the weather reported by the national meteorological service for the acquisition region at the time of recording, and normal denotes clear weather belonging to none of the other three groups. Over the train/test split, the groups comprise $8/6$ (normal), $45/19$ (overcast), $7/3$ (rain), and $6/2$ (snow) sequences; the per-sequence assignment is given in Table~\ref{tab:app_sequences}.
\subsection{Labeling Program and Label Statistics}
\label{app:labeling}

The 3D object labels were annotated by human annotators using a labeling program developed specifically for K-Radar+ (Fig.~\ref{fig:labeling}). The program renders every frame both in bird's-eye view and in 3D, alongside the synchronized camera image and a per-object view that crops the selected box, so that each box can be placed precisely and then reviewed by the annotators.

\emph{Label statistics.} K-Radar+ provides $133{,}373$ 3D object labels over three classes: $83{,}393$ Sedan, $39{,}481$ Bus-or-Truck, and $10{,}499$ Pedestrian. Sedan and Bus-or-Truck together account for $92.1\%$ of the labels, which is why, as in K-Radar \cite{kradar}, the experiments of the main paper are run on those two majority classes (Section~4.1 of the main paper).

\emph{Per-class detection performance.} Table~\ref{tab:app_perclass} breaks the two-class averages of Table~2 of the main paper down by class, for one representative network per modality. Every modality detects Sedan considerably better than Bus-or-Truck, and the ordering is the same for radar, LiDAR, and camera and for both metrics. That the three sensors agree places the gap in the dataset rather than in any one of them; the label counts above and the intrinsic difficulty of the larger class are both candidate explanations, which these results do not separate.

\begin{table}[t]
\centering
\footnotesize
\setlength{\tabcolsep}{4pt}
\begin{tabular}{llccc}
\toprule
Input & Network & Average & Sedan & \begin{tabular}[c]{@{}c@{}}Bus-or-\\ Truck\end{tabular} \\
\midrule
ADC & \FDRAIN{} & 47.72/52.38 & 58.01/62.28 & 37.43/42.47 \\
LPC & PV-RCNN & 45.55/49.05 & 58.79/62.21 & 32.32/35.88 \\
Image & CaDDN & 27.96/31.14 & 42.29/45.78 & 13.62/16.51 \\
\bottomrule
\end{tabular}
\caption{Per-class detection performance on the K-Radar+ test split, as ${\rm mAP}_{3D}$\,/\,${\rm mAP}_{BEV}$ (in \%) at IoU 0.3. Input notation follows Table~2 of the main paper: ADC is the raw radar cube, LPC the LiDAR point cloud, and Image the monocular front-left camera.}
\label{tab:app_perclass}
\end{table}

\subsection{Distribution and Licensing}
\label{app:distribution}

K-Radar+ will be distributed for research purposes via Google Drive, and the tap point of the release is what makes this channel possible. K-Radar~\cite{kradar} released the RAED tensor---a representation downstream of the irreversible power detection, hence not regenerable from any more compact form---at roughly $300$\,MB per frame; its radar data alone amounts to about $10.5$\,TB ($300$\,MB $\times$ ${\sim}35$K frames) and therefore had to be shared by shipping physical hard drives. K-Radar+ will instead release the raw ADC at $16.8$\,MB per frame, from which the RAED tensor is regenerated with the SP chain and tutorial notebooks of the release; the complete radar ADC amounts to about $1.18$\,TB ($16.8$\,MB $\times$ ${\sim}35$K frames $\times$ $2$ for the SR and LR modes), which Google Drive accommodates comfortably.

\emph{Access to the array information.} The exact antenna-array coordinates of the AFI921 constitute a key proprietary asset of the sensor manufacturer. They will therefore be released through a research agreement rather than through the open download: non-commercial research institutions obtain the exact coordinates, together with the per-mode phase calibration, from the manufacturer upon request. Every other component of K-Radar+---the raw ADC, the manufacturer's radar point cloud, all other sensor modalities, the 3D object labels, and the complete SP chain with tutorial notebooks---will be in the open download; the research agreement is the access route for the array information alone. Accordingly, Fig.~3 of the main paper uses an illustrative antenna configuration that reproduces the aperture dimensions but not the actual element placement.

\emph{Privacy.} All vehicle license plates and pedestrian faces in the camera images of the release are blurred to protect personal information.

\emph{Licensing.} The K-Radar+ dataset will be published under the CC BY-NC-ND license, and the code under the Apache License 2.0.

\section{Signal Processing from ADC to RAED}
\label{app:sp}

K-Radar+ will be released together with the signal-processing implementation that reproduces every intermediate representation of Fig.~1 of the main paper from the raw ADC. It is organized as the stages of the SP chain~\cite{radar_fundamentals}, and a tutorial notebook walks a single frame through all of them; this appendix states what each stage does and what its output contains.

\emph{ADC cube.} Each frame is stored as int16 directly in the layout of the ADC cube $X$ of the main paper: $2048$ fast-time samples $\times$ $64$ chirps $\times$ $(4 \times 16)$ channels, the channel axis running over the $N_{\mathrm{sa}}=4$ TDMA sub-arrays and the $N_{\mathrm{rx}}=16$ RX.

\emph{Range and Doppler transforms.} Per sub-array, a Hamming window and an FFT along fast time keep the one-sided $1024$ range bins; a Hamming window and a $64$-point FFT along slow time, followed by an \texttt{fftshift}, form the Doppler axis; and a slow-time phase correction $\exp(-j2\pi k\,\mathrm{sa}/256)$ compensates the chirp offset of each sub-array. The result is the per-channel complex RD tensor $s$ of the main paper, of shape $(1024, 64, 4 \times 16)$ there and held here with the sub-array axis leading, $(4, 1024, 64, 16)$ over sub-array, range, Doppler, and RX. In \FDRAIN{} this stage is what LSP replaces with learnable windows and DFT matrices.

\emph{Virtual array and steering basis.} The $N_{\mathrm{tx/sa}} = 3$ TX of each of the $4$ sub-arrays combine with the $16$ RX into the $N_v = 192$ virtual channels, each carrying its coordinates $(Y_v, Z_v)$ in units of $\lambda$. The steering vectors follow Eqs.~(3)--(4) of the main paper and are evaluated on a grid of $161$ azimuth bins ($\pm 60^\circ$ in $0.75^\circ$ steps) and $16$ elevation bins ($1.25^\circ$ steps), both grids symmetric about boresight; assembled over all these directions they form the steering basis. The $Y$ axis is densely populated at $\lambda/2$ spacing whereas the $Z$ axis is sparser and irregular, which is the physical reason the elevation response is coarser than the azimuth response. For the session-B sequences, acquired with the sensor rolled by $180^\circ$, the roll is the rigid transform $(Y_v, Z_v) \rightarrow (-Y_v, -Z_v)$ of the antenna-array coordinates (Section 4.4 of the main paper), so the chain is run with the sign-flipped coordinates and every other stage is left unchanged.

\emph{De-multiplexing, calibration, and beamforming.} For each reduced Doppler bin $d$, the virtual channel $v = (\mathrm{sa}, \mathrm{tx}, \mathrm{rx})$ reads the shifted bin $(d + 16\,\mathrm{tx}) \bmod 64$, which is Eq.~(2) of the main paper. The released per-channel phase calibration $c_v$ is applied \emph{inside} this gather, before the coherent sum---applying it afterwards leaves the channels misaligned---and the calibrated channels are then combined against the steering basis by Bartlett beamforming (Eq.~(5) of the main paper). The result is the RAED tensor $P$ of shape $(1024, 16, 161, 16)$ over range, reduced Doppler, azimuth, and elevation.

\emph{Projections.} Because $P$ cannot be displayed directly, the notebook folds it onto the range-azimuth, range-Doppler, and azimuth-elevation planes; the range-azimuth fold is the same marginalization that \PTC{} applies to $P$ in \FDRAIN{} (Section~3.2 of the main paper). At every stage the notebook overlays the physical indices derived from the ground-truth boxes---range bin, azimuth bin, and elevation bin---so that each representation can be checked against the labels frame by frame.

\section{\FDRAIN{} Implementation Details}
\label{app:impl}

Table~\ref{tab:app_params} lists the learnable parameter count of every block of Eq.~(1) of the main paper, measured on the trained model that the main-paper tables report. The physical path of \AINB{} contributes exactly zero: every constant it consumes---the demux indices, the phase calibration $c_v$, the antenna-array coordinates, and the steering basis assembled from them---is registered as a buffer, so all $9{,}360{,}175$ learnable parameters belong to LSP, \RS{}, and \PTC{}.

\begin{table}[t]
\centering
\footnotesize
\setlength{\tabcolsep}{4pt}
\begin{tabular}{llr}
\toprule
Block & Learnable components & Parameters \\
\midrule
LSP & \begin{tabular}[c]{@{}l@{}}learnable windows and\\ DFT matrices\end{tabular} & $4{,}204{,}608$ \\
\AINB{} & \begin{tabular}[c]{@{}l@{}}none: $c_v$, $(Y_v, Z_v)$, $a_v$\\ are all buffers\end{tabular} & $0$ \\
\RS{} & \begin{tabular}[c]{@{}l@{}}$\Delta W$ $989{,}184$; MLP $2{,}370$;\\ gate $g$ $1$\end{tabular} & $991{,}555$ \\
\PTC{} & \begin{tabular}[c]{@{}l@{}}polar encoder, BEV neck,\\ detection head\end{tabular} & $4{,}164{,}012$ \\
\midrule
Total & & $9{,}360{,}175$ \\
\bottomrule
\end{tabular}
\caption{Learnable parameter count per block of \FDRAIN{}.}
\label{tab:app_params}
\end{table}

\emph{LSP.} The front-end that maps the raw ADC cube $X$ to the per-channel complex RD tensor $s$ in Eq.~(1) of the main paper follows ADCNet~\cite{adcnet}: element-wise learnable windows followed by learnable DFT matrices realize the one-sided range transform ($2048 \rightarrow 1024$) and the per-sub-array $64\times64$ Doppler transform, with the fftshift absorbed into the matrix as a column permutation, so that the output axes are exactly the $(r, d, (\mathrm{sa}, \mathrm{rx}))$ of $s$, of shape $(1024, 64, 4 \times 16)$. Matrices are initialized with the perturbed-DFT strategy, $M = M_{\mathrm{DFT}} + \mathcal{N}(0, \gamma^2)$ with $\gamma = 0.1$, and complex values are carried as split real/imaginary parts. Two properties of this arrangement are worth recording. The ADC input is real, so the complex matrix product of the range transform reduces exactly to two real matrix products, gradients included. The Doppler window is one scalar per chirp and therefore commutes with the range transform, so applying it after the range stage---as the implementation does---is identical to applying it to $X$, and this remains true for the learned matrices.

\emph{\AINB{}.} The module first restricts $s$ to the first $740$ of its $1024$ one-sided range bins---the $74$\,m region of interest at $0.1$\,m per bin, which covers the evaluation region of Section~4.1 of the main paper---and evaluates the demux of Eq.~(2) of the main paper as a single gather with a precomputed index buffer, so that the per-channel phase calibration $c_v$ of that equation multiplies each virtual channel immediately after the gather and before the coherent sum of Eq.~(5). The steering vectors $a_v(\theta, \phi)$ of Eqs.~(3)--(4), assembled over the $N_\theta = 161$ azimuth and $N_\phi = 16$ elevation directions into the steering basis, are precomputed once from $(Y_v, Z_v)$ and held as a buffer. The Bartlett power of Eq.~(5) is then evaluated in chunks of four reduced Doppler bins $d$, and the elevation and Doppler aggregation that Section~3.2 of the main paper assigns to \PTC{} is fused into the same loop: each chunk of $P(r, d, \theta, \phi)$ is reduced as soon as it is formed, so the RAED tensor is never materialized over all $(r, d)$ at once. The fused loop is functionally the chain of Eq.~(1)---form $P$, then aggregate---and differs from it only in the order of summation. What crosses into the learnable part of \PTC{} is therefore the two-channel polar RA map of Section~3.2 of the main paper, $\mathrm{RA} \in \mathbb{R}^{2 \times N_r \times N_\theta}$ in dB over the region of interest, with $N_\theta = 161$.

\emph{\RS{}.} Eq.~(6) of the main paper replaces $w_v = a_v$ by $w_v = a_v + \Delta w_v$, and the two terms of $\Delta w_v$ in Eq.~(7) carry the parameters of Table~\ref{tab:app_params}: the free correction $\Delta W \in \mathbb{C}^{192 \times N_\theta \times N_\phi}$ with $N_\theta = 161$ and $N_\phi = 16$ accounts for $989{,}184$ real parameters, and the MLP term uses a positional encoding of $(Y_v, Z_v)$ over eight octaves ($2 + 4 \times 8 = 34$ dimensions) followed by a $34 \rightarrow 64 \rightarrow 2$ MLP ($2{,}370$) behind the single scalar gate $g$. Only $\Delta W$ and $g$ are initialized to zero; the MLP is initialized at random but enters solely through $g$, so $\Delta w_v$ is exactly zero at initialization and, as Section~3.3 of the main paper states, the beamforming of \FDRAIN{} is then numerically identical to the physical solution $w_v = a_v$. The residual is added after the steering basis of the frame's mounting has been selected, so a single $\Delta w_v$ applies identically to frames from both mountings---the consistency requirement that Appendix~\ref{app:flip} makes precise.

\emph{\PTC{} and the detection head.} The RA map is standardized per frame and channel and passed through a $3\times3$ stem ($2 \rightarrow 32$). The polar CNN encoder that downsamples range and azimuth is four stages with $(64, 128, 192, 256)$ channels and (range, azimuth) strides $(2,1)$, $(2,1)$, $(2,2)$, $(2,2)$, reducing ($N_r$, $N_\theta$) = ($740$, $161$) to ($47$, $41$) with ceiling at odd sizes; the $41$ azimuth cells are $3.0^\circ$ wide. The precomputed fixed-grid bilinear resampling that converts the polar features to a Cartesian bird's-eye-view stores its normalized sampling coordinates as a buffer, which is what makes the transform carry zero learnable parameters; it covers $x \in [0, 72]$\,m and $y \in [-16, +16]$\,m at $0.4$\,m, an $80 \times 180$ BEV grid, and zero-pads the cells that fall outside the sector the radar observes. The BEV neck is two $3\times3$ convolutions ($256 \rightarrow 256$), and it feeds the anchor-based head~\cite{complexyolo} with focal classification, SmoothL1 box regression, and direction classification, which places two orientations ($0$ and $\pi/2$) of two class anchors at every BEV cell, $57{,}600$ anchors in total.

\emph{Training.} Batch size, learning rate, and the number of epochs are fixed across all experiments of the main paper and of this appendix: batch $8$, learning rate $10^{-3}$ with a cosine schedule, $10$ epochs, in single precision. The optimizer is AdamW with $\beta = (0.9, 0.99)$ and weight decay $0.01$.

\emph{Computing infrastructure.} All experiments were run on a single Intel Core i9-10900X CPU at $3.70$\,GHz and a single NVIDIA GeForce RTX 3090 GPU with $24$\,GiB of VRAM, under Ubuntu 18.04 LTS, Python 3.9.7, and PyTorch 1.9.0.

\section{Qualitative Results}
\label{app:qualitative}

\begin{figure}[!t]
\centering
\includegraphics[width=0.94\columnwidth]{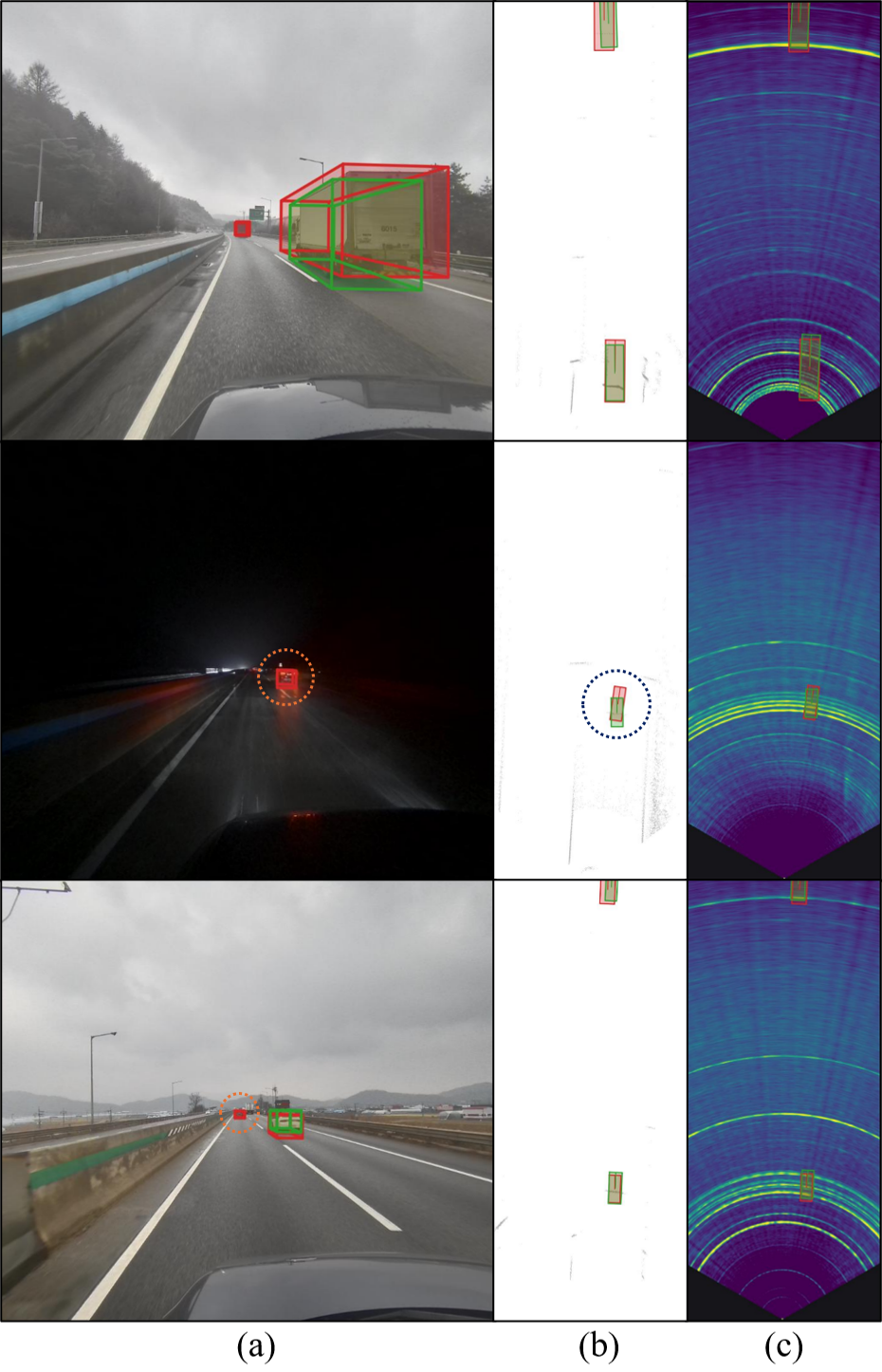}
\caption{Qualitative results for three scenes (rows): (a) the front-left camera image with CaDDN, (b) the LiDAR point cloud in bird's-eye view with PV-RCNN, and (c) the RAED tensor in bird's-eye view with \FDRAIN{}. Red boxes are the ground truth and green boxes the predictions. The orange dashed circles in (a) mark objects the camera detector misses; the navy dashed circle in (b) marks a target the LiDAR detector localizes inaccurately. In both cases (c) keeps a prediction on the target.}
\label{fig:qualitative}
\end{figure}

Figure~\ref{fig:qualitative} shows the detections of one representative network per modality on the same frames, referenced from Table~2 of the main paper. The two failure modes visible there are the ones the per-weather breakdown of Section~4.3 of the main paper reports in aggregate: the camera detector loses objects that are distant or poorly lit, and the LiDAR detector localizes less accurately where the weather removes part of its returns.

\section{Multi-Seed Statistics}
\label{app:seeds}

All tables in the main paper report a single run per configuration. This appendix repeats the ablation of Table~4 of the main paper over five training seeds per configuration, under the same fixed recipe of Section~4.1 of the main paper, and reports the mean and standard deviation over those five runs in Table~\ref{tab:app_seeds}; the runs reported in the main paper are among the five of their respective rows.

\begin{table}[t]
\centering
\small
\begin{tabular}{cccc}
\toprule
\AINB{} & \RS{} & ${\rm mAP}_{3D}$ & ${\rm mAP}_{BEV}$ \\
\midrule
\ding{55}$^{a}$ & \ding{55} & $36.68 \pm 1.27$ & $41.73 \pm 1.49$ \\
\checkmark$^{b}$ & \ding{55} & $44.49 \pm 0.48$ & $49.20 \pm 0.64$ \\
\checkmark & \checkmark & $\mathbf{47.63 \pm 0.08}$ & $\mathbf{52.43 \pm 0.62}$ \\
\bottomrule
\end{tabular}
\caption{Mean $\pm$ standard deviation over five training seeds (${\rm mAP}_{3D}$ and ${\rm mAP}_{BEV}$ in \%, at IoU 0.3, averaged over the two classes). $^{a}$\,Learnable beamforming without antenna information. $^{b}$\,Physics-only steering ($w_v = a_v$).}
\label{tab:app_seeds}
\end{table}

Averaged over seeds, \RS{} contributes $+3.14$ ${\rm mAP}_{3D}$ and \AINB{} a further $+7.81$, against the $+2.52$ and $+9.36$ of the single runs reported in Section~4.5 of the main paper: the same ordering with a somewhat larger contribution attributed to \RS{} and a somewhat smaller one to \AINB{}. The ordering also holds run by run, and by a margin: the weakest run of the full configuration exceeds the strongest run without \RS{} by $2.34$ points, and the weakest run without \RS{} exceeds the strongest run without either module by $5.77$ points, so the three configurations do not overlap at all. This is the strongest form of the statement in Section~4.5 of the main paper that the gain is consistently positive across training seeds.

\section{Structure and Qualitative Effect of \RS{}}
\label{app:rs_struct}

Table~4 of the main paper ablates \RS{} as a whole. This appendix decomposes it: Table~\ref{tab:app_rs_struct} reports variants that change only the structure of the residual of Eq.~(7) of the main paper, each trained under the same fixed recipe on one seed.

Two readings follow. First, the azimuth dependence of the residual is where the gain lives: collapsing the elevation axis (``azimuth only'') keeps one sixteenth of the free parameters, $61{,}824$ instead of $989{,}184$, and lands within a point of the free-$\Delta W$ variant, whereas collapsing the azimuth axis as well (``per channel'') falls below the \RS{}-removed baseline. Because each variant is a single run, the seed spread of Appendix~\ref{app:seeds} bounds what such a comparison resolves: only the per-channel drop is large enough to read against it ($-3.39$ against the full residual), whereas the ordering among the top three variants, and the $0.87$ by which the per-channel variant falls below the \RS{}-removed baseline, sit within run-to-run variation. Read at that resolution, the elevation axis is compressible and the azimuth axis is not. Second, the vector-gate variant replaces the scalar $g$ of Eq.~(7) of the main paper by one gate per virtual channel and starts it at $0.1$ instead of zero; since the MLP behind the gate is initialized at random, this is the only variant whose residual is nonzero at initialization, so \FDRAIN{} no longer begins at the physical solution $w_v = a_v$.

\begin{table}[t]
\centering
\footnotesize
\setlength{\tabcolsep}{3pt}
\begin{tabular}{llcc}
\toprule
Variant & Residual structure & ${\rm mAP}_{3D}$ & $\Delta$ \\
\midrule
full & $\Delta W\,(192, N_\theta, N_\phi) + g\cdot$MLP & $\mathbf{47.72}$ & --- \\
no MLP & $\Delta W$ only, $g\cdot$MLP removed & $47.13$ & $-0.59$ \\
azimuth only & \begin{tabular}[c]{@{}l@{}}$\Delta W\,(192, N_\theta, 1)$,\\ shared over $\phi$\end{tabular} & $46.98$ & $-0.74$ \\
vector gate & \begin{tabular}[c]{@{}l@{}}$g \in \mathbb{R}^{192}$, one per channel,\\ initialized to $0.1$\end{tabular} & $45.75$ & $-1.97$ \\
MLP only & $g\cdot$MLP only, $\Delta W$ removed & $45.12$ & $-2.60$ \\
none & \RS{} removed ($w_v = a_v$) & $45.20$ & $-2.52$ \\
per channel & \begin{tabular}[c]{@{}l@{}}$\Delta W\,(192, 1, 1)$,\\ shared over $(\theta, \phi)$\end{tabular} & $44.33$ & $-3.39$ \\
\bottomrule
\end{tabular}
\caption{Structure of the residual steering (${\rm mAP}_{3D}$ in \%, at IoU 0.3, averaged over the two classes; everything outside Eq.~(7) of the main paper left unchanged). $\Delta$ is measured against the adopted full residual. The ``full'' and ``none'' rows are the two \RS{} settings of Table~4 of the main paper on the seed that table reports; Table~\ref{tab:app_seeds} gives their statistics over seeds.}
\label{tab:app_rs_struct}
\end{table}

\begin{figure}[!t]
\centering
\includegraphics[width=0.75\columnwidth]{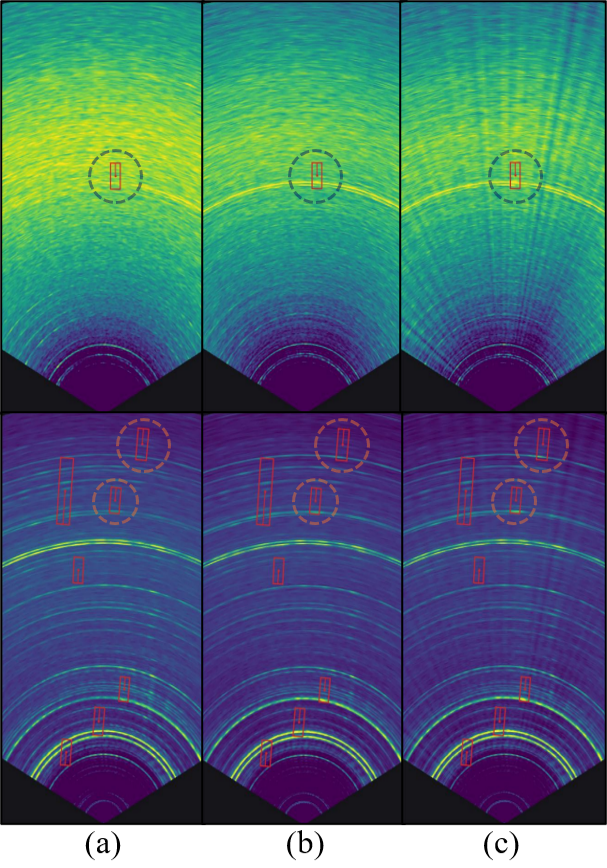}
\caption{The RAED tensor of Eq.~(5) of the main paper, aggregated over elevation and Doppler into the polar RA map, for two scenes (rows): (a) the classical SP chain, (b) \FDRAIN{} with \RS{} disabled, and (c) the full \FDRAIN{}. Red boxes are the ground-truth objects. In the top row, the dark dashed circle marks a target embedded in a noisy region: the learned front-ends suppress the surrounding noise, so the target stands out against a cleaner background. In the bottom row, the orange dashed circles mark distant vehicles whose returned power becomes more distinct in the same direction; with \RS{} the angular extent of those returns also tends to be better defined. Color scales are per-panel; absolute dB is not comparable between the learned and the classical maps, since the learned front-end rescales power---the comparison is structural.}
\label{fig:rs_vis}
\end{figure}

Figure~\ref{fig:rs_vis} visualizes the static refinement of the steering weights that \RS{} applies on top of the physical pattern, referenced in Section~3.3 of the main paper. Quantitatively the refinement is small: the map of the full model correlates at $0.99$ with that of the \RS{}-disabled variant, with a slight further sharpening of the azimuth mainlobe and a mild reshaping of the sidelobes---consistent with its role as a zero-initialized residual on the physical basis and with its array-bound behavior at transfer (Appendix~\ref{app:flip}).

\section{Output-Flip Equivalence}
\label{app:flip}

The azimuth grid ($\pm 60^\circ$ in $0.75^\circ$ steps, $N_\theta = 161$) and the elevation grid are both symmetric about boresight, so the joint azimuth-elevation reflection $\mathcal{M}_{\theta,\phi}$ is an exact index permutation. Since $u_y(-\theta, -\phi) = -u_y(\theta, \phi)$ and $u_z(-\phi) = -u_z(\phi)$ hold exactly (odd sines, even cosine), the steering bases built from the original and sign-negated antenna-array coordinates are bit-exact mirror images of each other,
\begin{equation}
a_v^{(+Y,+Z)}(-\theta, -\phi) \;=\; a_v^{(-Y,-Z)}(\theta, \phi).
\label{eq:app_mirror}
\end{equation}
Applied inside the Bartlett power that forms the RAED tensor, this yields the output-flip identity for the full \RS{}-equipped beamformer at the level of $P$:
\begin{gather}
\mathcal{M}_{\theta,\phi}\!\left[P\big(\tilde{s};\, a^{(+Y,+Z)} + \Delta w\big)\right] \nonumber\\
=\; P\big(\tilde{s};\, a^{(-Y,-Z)} + \mathcal{M}_{\theta,\phi}[\Delta w]\big);
\label{eq:app_flip}
\end{gather}
since every stage after \AINB{} consumes $P$ (the elevation/Doppler aggregation of \PTC{} and onward), the equality propagates bit-exactly through the rest of the network. Mirroring the output is therefore \emph{not} equivalent to correcting the coordinates once $\Delta w \neq 0$: it silently replaces the trained residual by its mirror image $\mathcal{M}_{\theta,\phi}[\Delta w]$. Exact equivalence is restored by mirroring the residual as well. Only the free tensor $\Delta W \in \mathbb{C}^{192 \times N_\theta \times N_\phi}$ needs flipping, along its azimuth and elevation indices: the $g \cdot \mathrm{MLP}$ term is one complex value per virtual channel, broadcast over angles, and hence mirror-invariant.

Setting (b) of the main paper (output mirror, RS off) matches the RS-off coordinate correction bit-exactly---the two settings produce identical polar maps on a verification batch---and the AP is $40.69/40.76$, equal to all digits. Setting (b$'$) (output mirror, trained RS kept) drops to $24.09/24.12$---a loss of $19.2$ $\mathrm{AP}_{3D}$ against the consistent settings, worse than disabling RS outright ($40.69$): the mirrored residual does not merely fail to help, it actively corrupts the map. This is also an independent measurement that the learned $\Delta W$ is asymmetric under $\mathcal{M}_{\theta,\phi}$; a mirror-symmetric residual would make (b$'$) and (b$''$) coincide. Setting (b$''$) (output mirror with $\Delta W$ mirrored alongside) restores the map equality and reproduces the default $43.26/43.26$ to all digits. The two equalities are identities of the implementation and hold for any training seed; only the magnitude of the (b$'$) collapse is specific to the seed evaluated.

\bibliography{main}

\end{document}